\documentclass[11pt,onecolumn]{IEEEtran}
\usepackage{amsmath,amssymb,graphicx,xcolor,tikz,xurl}
\usepackage[numbers,sort&compress]{natbib}
\usepackage{hyperref}
\hypersetup{hidelinks}
\usetikzlibrary{arrows.meta,positioning,shapes.geometric,fit,calc,backgrounds,decorations.pathmorphing}
\graphicspath{{Images/}}
\newcommand{\pnl}[4]{\begin{minipage}[t]{#1}\raggedright{\sffamily\fontsize{8}{9.6}\selectfont\textbf{#2}\enspace #3}\\[0.6mm]\includegraphics{#4}\end{minipage}}
\begin{document}
\title{DIVE: A Differentiable Digital Twin for Integrated Voyage Exposure Minimization via Adaptive Ship-Speed Optimization}
\author{Indu Kant Deo, Tushar Kant Deo, Akash Venkateshwaran, and Rajeev K. Jaiman\thanks{Indu Kant Deo, Akash Venkateshwaran, and Rajeev K. Jaiman are with the Department of Mechanical Engineering, The University of British Columbia, Vancouver, British Columbia V6T 1Z4, Canada (emails: indukant@student.ubc.ca; akashv22@student.ubc.ca; rjaiman@mech.ubc.ca). Tushar Kant Deo is an independent researcher, Bangalore, Karnataka 560103, India (email: tusharkantdeo@gmail.com).}}
\markboth{DIVE: A Differentiable Digital Twin for Integrated Voyage Exposure Minimization}{Deo et al.}
\maketitle
\begin{abstract}
Commercial shipping is a major source of underwater noise worldwide. Reducing the acoustic exposure of marine mammals through ship-speed management requires balancing source level and exposure duration while satisfying voyage constraints. We develop a \textbf{D}ifferentiable Digital Twin for \textbf{I}ntegrated \textbf{V}oyage \textbf{E}xposure minimization (DIVE) for adaptive voyage planning. DIVE separates environmental sensitivities from operational gradients, enabling repeated speed optimization without additional acoustic propagation calculations. We derive analytical bounds on exposure reduction and examine their dependence on the vessel source-speed relationship. For a stationary killer whale in the Salish Sea, the optimized speed profile reduces exposure by 10 dB relative to constant speed, reaching the analytical bound and approaching the dynamic programming benchmark within 0.1 dB in 22 iterations. Across 112 environmental scenarios, absolute exposure varies by over 10 dB, while the reduction relative to a voluntary slowdown averages 7.87 dB with a standard deviation of 0.005 dB, increasing to 0.9--1.4 dB when speed varies near the whale. Across 50 simulated voyages with five moving whales and traffic, adaptive replanning reduces mean exposure by 2.8 dB (95\% interval 2.2--3.4 dB) relative to the voluntary slowdown, consuming 1.1 t more fuel. A distance-based slowdown with schedule recovery performs similarly, while optimization at departure reduces exposure by a further 1.1 dB. These findings demonstrate the potential of differentiable acoustic digital twins for ship-noise mitigation under environmental and operational uncertainty.
\end{abstract}

\section{Introduction}\label{sec:1}
Underwater noise from marine vessels can interfere with communication, navigation and prey detection in marine mammals~\cite{duarte2021soundscape,erbe2019effects,richardson1995marine}. In the Salish Sea, vessel noise overlaps the frequencies used by endangered Southern Resident killer whales for communication and echolocation~\cite{veirs2016ship,holt2009speaking}. The sound received by a whale depends on the vessel source level, the propagation conditions and the relative motion of the vessel and the whale. Even at constant speed, changes in bathymetry, sound speed and seabed properties along a route can substantially alter the received level. Slowing down reduces the source level but increases the time the vessel spends near the whale. Assessing the benefit of a slowdown therefore requires integrating the exposure over the voyage.

Vessel-speed management is one of the most readily implementable operational strategies for mitigating underwater radiated noise. During the Haro Strait trials of the Enhancing Cetacean Habitat and Observation (ECHO) program, measured source levels decreased by several decibels for most vessel classes~\cite{macgillivray2019slowing}. Subsequent studies estimated the reduction in noise received by Southern Resident killer whales~\cite{joy2019potential} and examined the effect of slower speeds on fuel consumption~\cite{leaper2019role}. The International Maritime Organization also recommends speed management as a means of reducing vessel noise~\cite{imo2023revised,imo2024urn}. For a fixed arrival time, the vessel must recover the time lost during a slowdown by increasing its speed elsewhere. This can raise fuel consumption and offset part of the acoustic benefit. The planning problem is to determine where to slow down and where to recover the lost time.

Acoustic digital twins integrate environmental observations, physics-based acoustic models and computational decision-making to support adaptive vessel operations~\cite{lee2022real,tzachor2023digital}. In our previous studies, we developed acoustic digital twins for predicting underwater radiated noise and optimizing vessel operations under varying environmental conditions~\cite{venkateshwaran2024multi,venkateshwaran2025mute,deo2025data}. MUTE-DSS integrates route planning with genetic algorithm-based vessel-speed optimization~\cite{venkateshwaran2025mute}, while our physics-guided probabilistic surrogate enables efficient prediction of transmission loss and its associated uncertainty~\cite{deo2025data}.
A local change in vessel speed affects the source level, the time spent in each region and the position of the vessel later in the voyage. Environmental variability also affects the propagation field and the relative performance of competing plans. In this study, we account for these dependencies in a differentiable formulation for constrained speed optimization and environmental sensitivity analysis.

Differentiable acoustic modeling provides a natural mathematical foundation for establishing these sensitivities. Adjoint methods have been used in underwater acoustics to estimate environmental parameters from acoustic measurements~\cite{hursky2004adjoint}. More recently, automatic differentiation has enabled sensitivity analysis across a range of acoustic propagation formulations, including ray and beam tracing, parabolic equations and full-wave simulations~\cite{chitre2023differentiable,lytaev2024automatically,stanziola2023jwave,teh2022adjoint}. Complementary advances in GPU-accelerated implementations of BELLHOP have substantially improved the computational efficiency of forward acoustic predictions~\cite{pisha2023bellhopcuda}. From the perspective of voyage optimization, however, environmental and operational sensitivities arise through fundamentally different physical mechanisms. Environmental perturbations modify the acoustic propagation field, whereas variations in vessel speed alter the source strength, vessel trajectory and exposure duration. Under the assumption of speed-independent propagation, these two sensitivity pathways can be decoupled, allowing the precomputed acoustic field to be reused throughout iterative vessel-speed optimization. This separation provides the computational foundation for efficient, gradient-based voyage planning under environmental uncertainty.

We present DIVE, a differentiable digital twin for minimizing integrated voyage exposure through adaptive ship-speed optimization. The Differentiable Acoustic Ray Tracing (DART) solver~\cite{diffjax_methods2026} provides the acoustic fields and their environmental derivatives. For a stationary whale in the Salish Sea, we derive how a change in speed on one leg affects exposure over the remaining voyage. We compare the optimized plans with an analytical bound, a discrete dynamic programming benchmark and a genetic algorithm. We then examine the exposure--fuel trade-off and assess how uncertainty in sound speed, bathymetry and seabed properties affects the choice between plans.

We then simulate 25 voyages with five moving whales and vessel traffic. The twin uses simulated observations to update the whale positions and reoptimizes the remaining voyage. We examine how traffic and forecast uncertainty affect both mean and individual exposure. In 50 additional voyages, we compare eight policies to assess the contributions of speed optimization, schedule recovery and forecast updates.

Section~\ref{sec:acoustic} describes the digital twin, and Sec.~\ref{sec:4} presents the exposure and optimization models. Sections~\ref{sec:5} and~\ref{sec:closedres} report the results for stationary and moving whales, respectively. We discuss the limitations in Sec.~\ref{sec:discussion} and summarize the findings in Sec.~\ref{sec:6}.

\section{Differentiable acoustic digital twin}\label{sec:acoustic}
\subsection{Acoustic prediction and vessel operations}

\begin{figure*}[tbp]
\centering
\includegraphics[width=\textwidth]{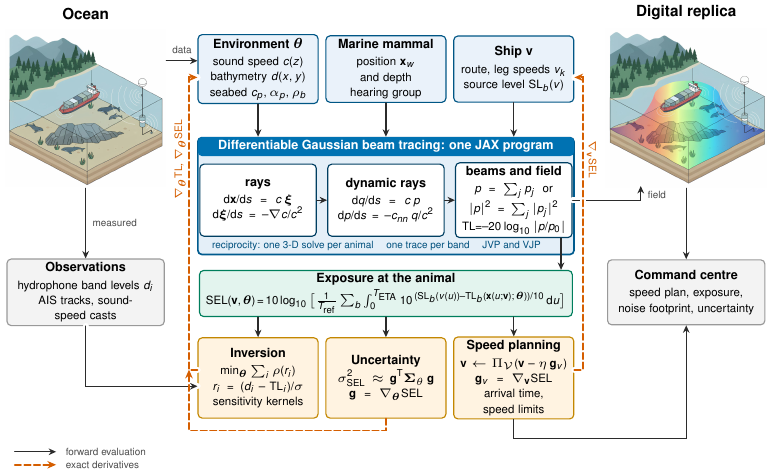}
\caption{DIVE uses DART fields for exposure prediction and speed planning. Environmental and vessel inputs determine transmission loss and exposure. Dashed paths indicate environmental sensitivities and speed gradients. Reciprocity supplies the route field from a source at each animal. The environmental-inversion component is described in the manuscript~\cite{diffjax_methods2026}.}
\label{fig:framework}
\end{figure*}

The cumulative acoustic exposure of a marine mammal depends on the propagation environment, vessel speed and relative positions of the vessel and the animal. Changes in sound speed, bathymetry and seabed properties affect how sound propagates through the ocean. Changes in vessel speed, on the other hand, affect the source level, vessel position and duration of exposure. DIVE accounts for these dependencies by computing the sensitivity of acoustic exposure to both environmental parameters and vessel speed, as illustrated in Fig.~\ref{fig:framework}.
Let $\mathbf A=\mathcal P(\boldsymbol\theta)$ denote the acoustic field computed for a set of environmental parameters $\boldsymbol\theta$. For prescribed animal trajectories $\mathbf r$ and a vessel-speed profile $\mathbf v$, the cumulative exposure objective is $\mathcal J=\mathcal E(\mathbf v,\mathbf A,\mathbf r)$. Assuming that sound propagation is independent of vessel speed and that animal trajectories remain fixed during differentiation, the corresponding sensitivities are
\begin{equation}
\label{eq:paths}
\nabla_{\boldsymbol\theta}\mathcal J=
\left(\frac{\partial\mathcal P}{\partial\boldsymbol\theta}\right)^{\mathsf T}
\nabla_{\mathbf A}\mathcal E,\qquad
\nabla_{\mathbf v}\mathcal J=
\left.\nabla_{\mathbf v}\mathcal E\right|_{\mathbf A,\mathbf r}.
\end{equation}

The first expression in Eq.~(\ref{eq:paths}) describes how changes in the environment affect acoustic exposure through sound propagation. The second describes how exposure changes with vessel speed for a given acoustic field. This separation allows us to reuse the computed acoustic field throughout the vessel-speed optimization, avoiding repeated sound propagation calculations.
 Animal forecasts and navigational decisions are updated independently of the gradient evaluation within the closed-loop planning framework.

\subsection{Acoustic propagation and reciprocity}
DART computes two- and three-dimensional underwater sound propagation using Gaussian beams in JAX. Each beam follows a central ray through the sound-speed field, with a paraxial state describing spreading around that ray. Surface and seabed reflections update the ray and beam states, and the beam contributions $p_j$ are accumulated at the receivers to construct the acoustic field. The coherent sum, $p=\sum_j p_j$, retains interference. The incoherent sum, $|p|^2=\sum_j|p_j|^2$, discards the phases and gives a smoother field. The formulation follows established Gaussian-beam theory~\cite{porter1987gaussian,porter2019beam}; its discretization and verification are reported in the manuscript~\cite{diffjax_methods2026}. Within DIVE, the acoustic solver provides transmission loss (TL) and its environmental sensitivities for subsequent exposure prediction and operational optimization. For either superposition scheme, transmission loss is defined as
\begin{equation}\label{eq:TL}
\mathrm{TL}=-20\log_{10}\!\left(|p|/|p_0|\right),
\end{equation}
where $p_0$ is the source reference at 1 m. Equation~(\ref{eq:TL}) defines the acoustic quantity tabulated along the route. Two configurations are used. The stationary-animal planning and uncertainty analyses (Secs.~\ref{sec:twin}--\ref{sec:twinuq}) use one incoherent full three-dimensional field at 1 kHz over a fluid seabed, reused across frequency bands as described in Sec.~\ref{sec:twin}. The closed-loop voyages (Secs.~\ref{sec:closedres} and~\ref{sec:clstudy}) use a precomputed atlas of frequency-dependent coherent Nx2D acoustic fields, obtained from independent two-dimensional radial calculations over an elastic seabed. This approximation retains in-plane refraction and boundary interactions while neglecting cross-bearing propagation effects.

Perturbations in sound speed or bathymetry can modify the locations of discrete propagation events, such as ray crossings of sound-speed knots and reflections from the seabed, thereby altering subsequent ray trajectories, beam dynamics and acoustic contributions at the receivers. DART accounts for these coupled sensitivities by differentiating both the event locations and the associated transformations of the ray and beam states. Computational efficiency is achieved through parallel beam tracing on a graphics processing unit (GPU) and selective evaluation at receivers within the estimated spatial support of each beam~\cite{diffjax_methods2026}. 

We use forward-mode automatic differentiation to evaluate acoustic-field sensitivities with respect to individual environmental parameters. These derivatives characterize the local response of the discretized propagation model about a prescribed environmental state. Finite perturbations, however, may induce changes in reflection sequences, intersected seabed facets or contributing beam populations, leading to nonsmooth acoustic responses and limiting the validity of first-order approximations. To assess the reliability of these sensitivities, we compare linearized predictions against acoustic fields independently recomputed for perturbed environmental conditions. The companion study~\cite{diffjax_methods2026} describes the sparse adjoint and trajectory recomputation used for reverse differentiation in environmental inversion.

For a stationary medium without currents, the principle of acoustic reciprocity permits interchange of the source and receiver locations under consistent monopole normalization~\cite{jensen2011computational}. Exploiting this property, we place a reciprocal acoustic source at the whale location and evaluate transmission loss at potential vessel positions along the prescribed route. The resulting spatial acoustic field is precomputed and reused to evaluate exposure and its sensitivity to vessel speed. Consequently, successive optimization updates require only evaluations of the stored acoustic field and vessel model, eliminating the need for repeated acoustic propagation calculations.

All acoustic propagation computations are performed in double precision using an 8 GB NVIDIA RTX 2000 Ada laptop GPU, JAX 0.11.2, CUDA 12.8, and Windows Subsystem for Linux 2. Voyage optimization is performed on an Intel Core Ultra 7 165H processor. Reported computational times exclude just-in-time compilation. For the stationary whale, the three-dimensional launch fan has 101 declinations over $\pm70^\circ$ and 180 requested azimuths over a full circle. Excluding the periodic duplicate endpoint yields 179 distinct azimuthal angles and a total of $101\times179=18{,}079$ beams. The nominal ray-tracing step length is 50 m.

\subsection{Environmental inputs and observation updates}
\label{sec:dss}
To account for evolving vessel-animal interactions, DIVE updates vessel and marine mammal positions throughout the voyage using a dynamic representation of the maritime environment. The geographical and environmental inputs comprise GEBCO 2020 bathymetry at 30$''$~\cite{gebco2020grid}, 145 traffic-separation features from NOAA electronic navigational charts with five hand-digitized connectors where the United States charts end, monthly SalishSeaCast sound-speed climatologies at ten stations~\cite{soontiens2016storm,soontiens2017modelling}, sediment provinces, Ocean Biodiversity Information System (OBIS) killer-whale records~\cite{obis2025}, and JOMOPANS-ECHO source spectra~\cite{macgillivray2021reference}. Marine mammal behavior, diving dynamics and movement patterns are parameterized using published studies, without additional calibration against local telemetry or survey data. Vessel traffic and sensor observations are simulated to establish a controlled numerical environment for assessing the performance of closed-loop voyage planning.

The closed-loop simulation advances at 30 s intervals, updating the simulated animal trajectories, their estimated positions, surrounding vessel traffic and the position of the vessel under study. At each time step, the acoustic model evaluates received sound levels and cumulative exposure at individual animals and hydrophone locations. The digital twin assimilates simulated sensor observations, updates its state estimates and generates operational alerts. At a coarser interval of 30 min, the remaining voyage is reoptimized using the updated animal forecasts and vessel state within a receding-horizon planning framework.

To represent discrepancies between the predicted and simulated acoustic environments, we introduce a spatially correlated perturbation to the simulated transmission loss and a vessel-specific source-level bias, with nominal standard deviations of 3 dB and 4 dB, respectively. The voyage planner and predicted acoustic footprint retain the nominal acoustic model, whereas the estimated source-level biases are incorporated exclusively into the hydrophone predictions. This distinction enables the assessment of operational decisions in the presence of prescribed acoustic-model uncertainties.

\subsection{Whale distribution, movement and tracking}
\begin{figure*}[tbp]
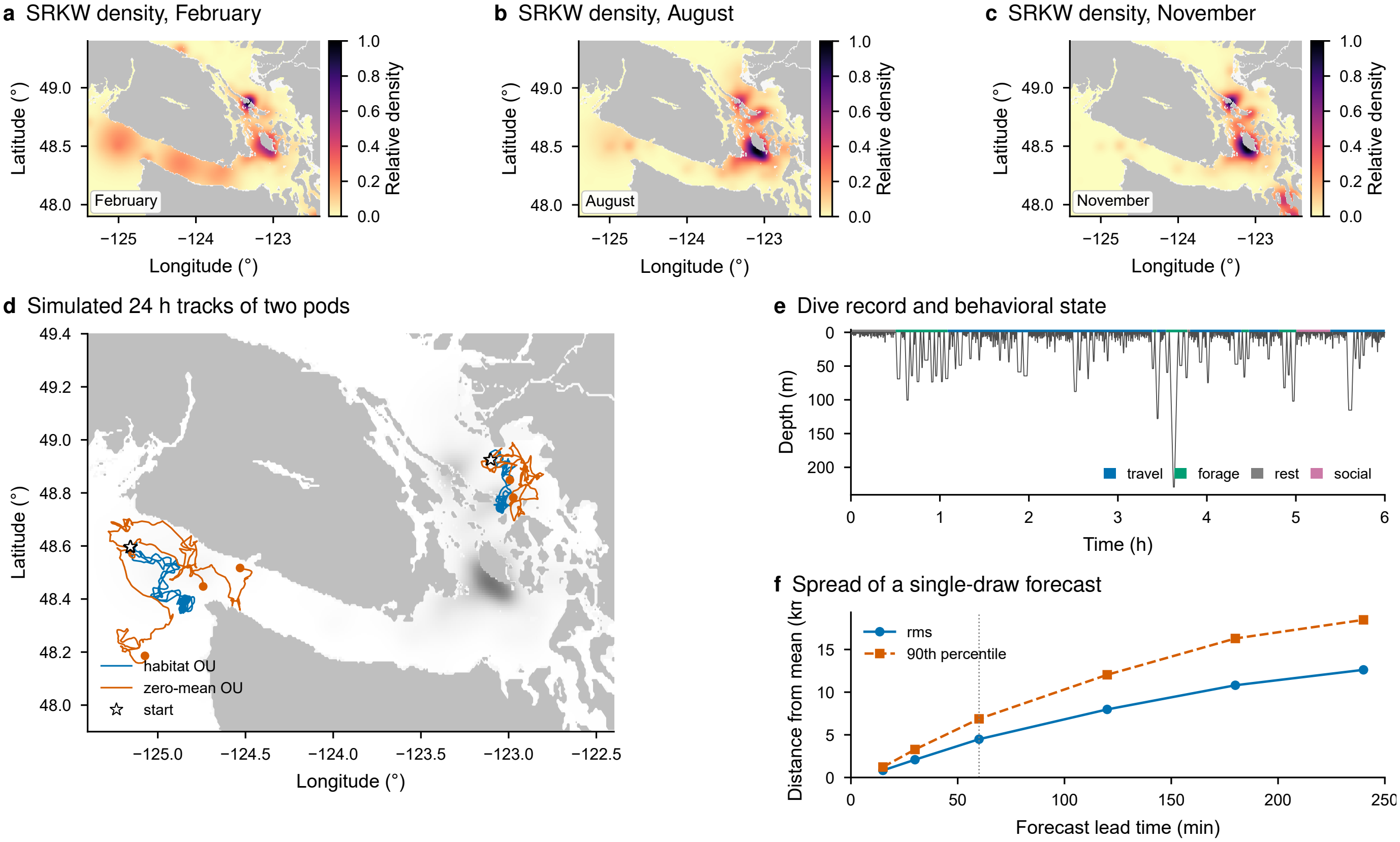

\centering
\pnl{53.5mm}{a}{SRKW density, February}{panels/comp_density_02.pdf}\hfill
\pnl{53.5mm}{b}{SRKW density, August}{panels/comp_density_08.pdf}\hfill
\pnl{53.5mm}{c}{SRKW density, November}{panels/comp_density_11.pdf}\\[2mm]
\pnl{81mm}{d}{Simulated 24 h tracks of two pods}{panels/comp_tracks.pdf}\hfill
\begin{minipage}[t]{81mm}
\pnl{81mm}{e}{Dive record and behavioral state}{panels/comp_dive.pdf}\\[1.5mm]
\pnl{81mm}{f}{Spread of a single-draw forecast}{panels/comp_spread.pdf}
\end{minipage}
\caption{Whale distribution, movement and dive depth. (a)--(c) Monthly SRKW densities normalized by their maxima. (d) August tracks of five whales in two pods over 24 h for the habitat model (blue) and zero-mean OU model (orange), with identical initial positions and random seeds. Dots indicate final positions. (e) Dive depth and behavioral state over 6 h. (f) Distance of one simulated track from the mean of 300 zero-mean OU tracks. The dotted line marks the 60 min forecast horizon.}
\label{fig:animals}
\end{figure*}

Marine mammal dynamics introduce a time-dependent and inherently uncertain component into voyage-scale acoustic exposure. To represent the spatial and seasonal variability of whale occurrence, we construct monthly habitat-density estimates from Southern Resident killer whale (SRKW) sighting records, which provide probabilistic priors for sampling initial whale positions (Fig.~\ref{fig:animals}). During each simulated voyage, individual animals undergo stochastic transitions between behavioral states, accompanied by changes in horizontal movement and diving dynamics. These processes govern the evolving source-receiver geometry and, consequently, the spatiotemporal distribution of acoustic exposure.

For the baseline C1M2 comparisons, we retain the zero-mean Ornstein--Uhlenbeck (OU) velocity model used in MUTE-DSS to facilitate consistent benchmarking against our earlier framework. As direct knowledge of animal trajectories is unavailable to the voyage planner, a sequential particle filter assimilates simulated visual sightings and acoustic detections to update the estimated spatial distributions of whale pods. The resulting position estimates provide the basis for short-term trajectory forecasts and adaptive vessel-speed optimization. A separate source-level filter accounts for vessel-specific acoustic biases, although these corrections are currently restricted to hydrophone predictions. Appendix~\ref{app:animals} provides the mathematical formulation of the habitat distribution, behavioral transitions, stochastic movement and observation-assimilation models.

\subsection{Vessel traffic and route selection}
\label{sec:vessels}
Vessel routing is performed prior to speed optimization using Dijkstra's shortest-path algorithm on a directed, 16-connected spatial grid with a cell size of 500 m~\cite{dijkstra1959note}. The graph edge costs incorporate navigational restrictions and traffic-separation principles associated with Rule 10 of the International Regulations for Preventing Collisions at Sea (COLREGs)~\cite{imo1972colregs}. Vessels follow the charted direction of each traffic lane, with routing penalties favouring shallow entry and exit angles and approximately perpendicular crossings. The edge-cost formulation effectively prohibits navigation against the prescribed traffic direction and restricts traversal of separation zones to crossing manoeuvres. On two-way routes, starboard-side navigation is enforced in accordance with the adopted interpretation of Rule 9. Grid cells with water depths less than the vessel draft plus the prescribed under-keel clearance, together with designated exclusion zones, are rendered inaccessible. Environmentally sensitive regions, such as SRKW critical habitat, may be assigned additional traversal costs to discourage passage. The resulting C1 reference route from Vancouver to the Pacific Ocean spans 154.6 nautical miles. In the present formulation, route selection is treated as a discrete graph-search problem and is therefore performed independently of the differentiable vessel-speed optimization.

Along the prescribed route, the vessel under study follows the optimized leg-wise speed profile. Background vessel traffic is generated using Poisson-distributed service arrivals between the region's 14 ports, with individual vessels routed by the same graph-based planner and represented as simulated automatic identification system (AIS) targets. Whale-watching vessels approach within 400 m of the animals' initial positions and remain in their vicinity for a prescribed duration.
At each tick the own ship evaluates the closest point of approach for traffic within 12 nautical miles, flagging a risk when it is below 1 nautical mile within 30 min. The model determines which vessel must give way in overtaking, head-on and crossing encounters using COLREG Rules 13--15 and 18. When required to give way, the vessel makes the smallest turn to starboard that clears all targets. If no such turn is available, it reduces speed. The maneuver lasts 10 min. A stand-on vessel may also take action under Rule 17 if the predicted separation becomes too small. We compute the source spectrum of each vessel from its class, length and speed using JOMOPANS-ECHO. We record the contribution of the vessel under study to each animal's exposure separately.

\section{Acoustic exposure and constrained voyage optimization}\label{sec:4}
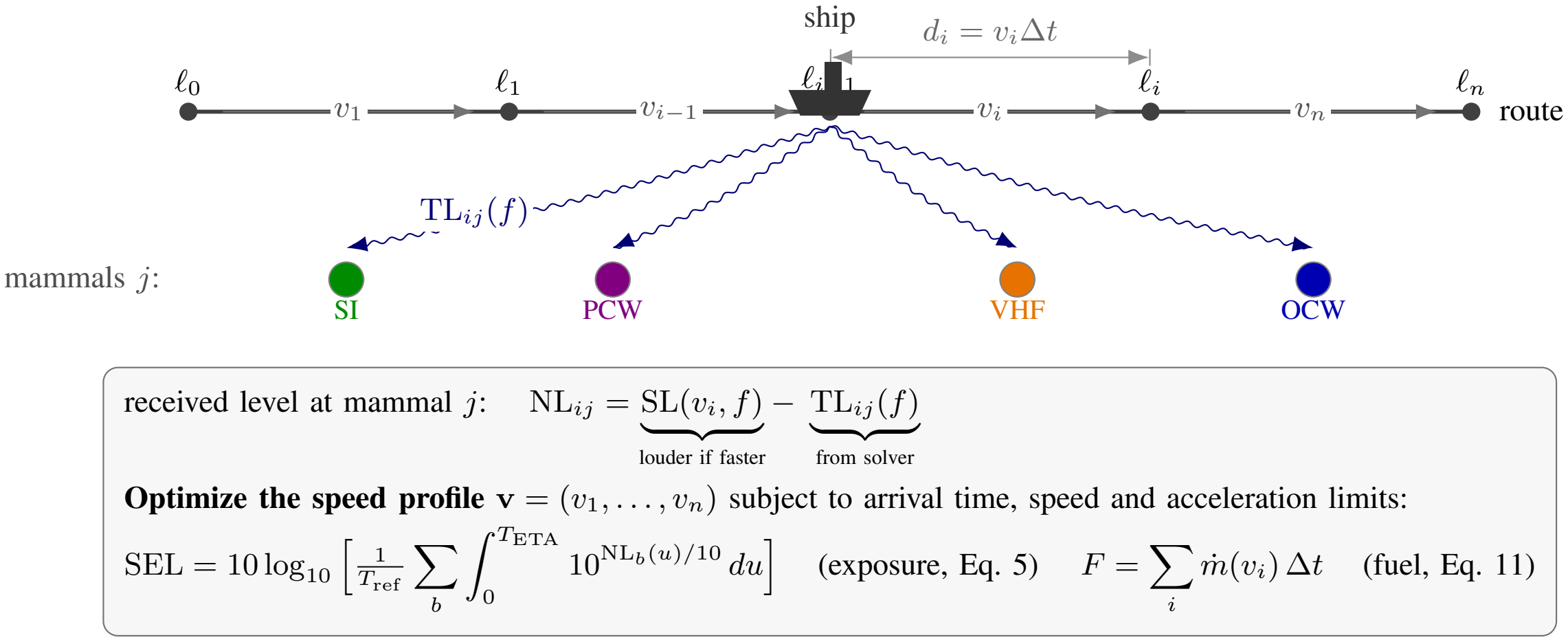
\begin{figure*}[tbp]
\centering
\begin{tikzpicture}[>={Latex[length=2mm]}, font=\small, scale=0.95, every node/.append style={scale=0.95}]
\def\yr{0}
\draw[line width=1.1pt, black!75] (0,\yr) -- (13,\yr);
\foreach \x/\lab in {0/0, 3.25/1, 6.5/{i{-}1}, 9.75/i, 13/n} {
  \fill[black!75] (\x,\yr) circle (2.6pt);
  \node[above=1pt] at (\x,\yr) {\footnotesize $\ell_{\lab}$};
}
\foreach \xa/\xb/\lab in {0/3.25/v_1, 3.25/6.5/{v_{i-1}}, 6.5/9.75/v_i, 9.75/13/v_n} {
  \draw[->, black!55] ($(\xa,\yr)+(0.35,0.0)$) -- ($(\xb,\yr)+(-0.35,0.0)$);
  \node[fill=white, inner sep=1pt, text=black!70] at ($(\xa,\yr)!0.5!(\xb,\yr)$) {\footnotesize $\lab$};
}
\node[right] at (13.15,\yr) {\footnotesize route};
\draw[|<->|, black!45] (6.5,\yr+0.55) -- (9.75,\yr+0.55) node[midway, above, black!60] {\footnotesize $d_i=v_i\Delta t$};
\begin{scope}[shift={(6.5,0.16)}]
  \fill[black!80] (-0.42,0.06) -- (0.42,0.06) -- (0.30,-0.20) -- (-0.30,-0.20) -- cycle; 
  \fill[black!80] (-0.05,0.06) rectangle (0.12,0.34); 
  \node[above=8pt, black!80] at (0,0.2) {\footnotesize ship};
\end{scope}
\def\ym{-1.7}
\foreach \x/\col/\lab in {1.6/{green!55!black}/SI, 4.3/{violet}/PCW, 8.4/{orange!90!black}/VHF, 11.4/{blue!70!black}/OCW} {
  \fill[\col] (\x,\ym) circle (5pt);
  \draw[black!50, line width=0.4pt] (\x,\ym) circle (5pt);
  \node[below=2pt, \col] at (\x,\ym) {\scriptsize \lab};
}
\node[left, black!70] at (-0.15,\ym) {\footnotesize mammals $j$:};
\foreach \x in {1.6, 4.3, 8.4, 11.4} {
  \draw[decorate, decoration={snake, amplitude=0.6pt, segment length=5pt}, ->, blue!45!black]
    (6.5,-0.15) .. controls ($(6.5,-0.9)!0.5!(\x,-0.9)$) .. ($(\x,\ym)+(0,0.32)$);
}
\node[blue!45!black, fill=white, inner sep=1pt] at (2.9,-1.02) {\footnotesize $\mathrm{TL}_{ij}(f)$};
\node[draw=black!55, rounded corners, fill=black!3, align=left, inner sep=6pt, font=\footnotesize]
  at (6.5,-3.95)
  {received level at mammal $j$: \quad
   $\mathrm{NL}_{ij}=\underbrace{\mathrm{SL}(v_i,f)}_{\text{louder if faster}}-\;\underbrace{\mathrm{TL}_{ij}(f)}_{\text{from solver}}$\\[5pt]
   \textbf{Optimize the speed profile} $\mathbf{v}=(v_1,\dots,v_n)$ subject to arrival time, speed and acceleration limits:\\[3pt]
   $\mathrm{SEL}=\displaystyle 10\log_{10}\Big[\tfrac{1}{T_{\mathrm{ref}}}\sum_b\int_0^{T_{\mathrm{ETA}}}10^{\mathrm{NL}_b(u)/10}\,du\Big]$ \;\; (exposure, Eq.~\ref{eq:SEL}) \quad
   $F=\displaystyle\sum_i \dot m(v_i)\,\Delta t$ \;\; (fuel, Eq.~\ref{eq:fuel})};
\end{tikzpicture}
\caption{Vessel motion along a fixed route. The vessel travels $d_i=v_i\Delta t$ on leg $i$. The endpoints $\ell_{i-1}$ and $\ell_i$ change with the speed plan, while the transmission-loss grid remains fixed. The received level along each leg determines its contribution to exposure.}
\label{fig:voyage}
\end{figure*}

We first consider a stationary animal. For a fixed route and arrival time, the speed profile determines the position of the vessel throughout the voyage (Fig.~\ref{fig:voyage}). We compute the sound exposure level (SEL) from the integral of the received mean-square pressure over the voyage duration $T_{\mathrm{ETA}}$.

\subsection{Exposure from the acoustic field}
\label{sec:exposure}
For vessel speed $v_i$ on leg $i$ and animal $j$, received noise level is
\begin{equation}
\label{eq:NL}
\mathrm{NL}_{ij}(f) = \mathrm{SL}(v_i,f) - \mathrm{TL}_{ij}(f),
\end{equation}
where the source spectrum follows the JOMOPANS-ECHO model~\cite{macgillivray2021reference}. Integrating over band $b$ retains its class-dependent reference speed and speed law,
\begin{equation}
\label{eq:SL}
\mathrm{SL}_b(v)=\mathrm{SL}_b^{\mathrm{ref}}+60\log_{10}\!\left(v/v_{\mathrm{ref}}\right).
\end{equation}
Transmission loss in Eq.~(\ref{eq:NL}) depends on position and environment. Vessel speed affects exposure through Eq.~(\ref{eq:SL}) and the position $\mathbf x(u;\mathbf v)$ at voyage time $u$. For piecewise-constant leg speed $v(u)$, the unweighted exposure is
\begin{equation}
\label{eq:SEL}
\mathrm{SEL}(\mathbf{v},\boldsymbol{\theta})
=10\log_{10}\!\left[\frac{1}{T_{\mathrm{ref}}}\sum_b\int_0^{T_{\mathrm{ETA}}}
10^{\,\left[\mathrm{SL}_b(v(u))-\mathrm{TL}_b\left(\mathbf{x}(u;\mathbf{v});\,\boldsymbol{\theta}\right)\right]/10}\,du\right].
\end{equation}
Equation~(\ref{eq:SEL}) gives dB re 1 $\mu$Pa$^2$ h for $T_{\mathrm{ref}}=3600$ s. To express the same exposure in dB re 1 $\mu$Pa$^2$ s, we add $10\log_{10}(3600)=35.563$ dB. The reference cancels in differences between plans. Because speed enters Eq.~(\ref{eq:SL}) equally in every band, we tabulate the band-summed level at the reference speed,
\begin{equation}
\label{eq:G}
G(s)=10\log_{10}\sum_b10^{[\mathrm{SL}_b(v_{\mathrm{ref}})-\mathrm{TL}_b(\mathbf x(s))]/10},
\end{equation}
on fixed nodes $s_0<s_1<\dots$ spaced evenly at about 500 m in along-route distance $s$. These nodes are independent of the leg end points $\ell_i(\mathbf v)$ of Fig.~\ref{fig:voyage}, and $G$ is taken linear in decibels between them, $G(s)=G_k+\gamma_k(s-s_k)$ on $[s_k,s_{k+1}]$. The along-route energy $E(s)=\int_0^s10^{G(s')/10}\,ds'$ is then closed form on every node interval,
\begin{equation}
\label{eq:Eint}
\int_{s_k}^{s}10^{G(s')/10}\,ds'=\frac{10^{G_k/10}\big(10^{\gamma_k(s-s_k)/10}-1\big)}{\gamma_k\ln 10/10},\qquad s_k\le s\le s_{k+1},
\end{equation}
where the limit for $\gamma_k=0$ is $10^{G_k/10}(s-s_k)$. For small slopes the numerator can be evaluated using $\operatorname{expm1}[\gamma_k(s-s_k)\ln(10)/10]$. Leg $i$ extends from $\ell_{i-1}$ to $\ell_i=\ell_{i-1}+v_i\Delta t$, with $\ell_0=0$.
The exposure accumulated along leg $i$ is
$Q_i=(v_i/v_{\mathrm{ref}})^6[E(\ell_i)-E(\ell_{i-1})]/v_i$.
Summing over the voyage gives
\begin{equation*}
\mathrm{SEL}(\mathbf{v},\boldsymbol{\theta})
=10\log_{10}\left(
\frac{1}{T_{\mathrm{ref}}}\sum_i Q_i
\right).
\end{equation*}
This expression integrates the interpolated field exactly while retaining the dependence of both leg endpoints on vessel speed.

\subsection{Attainable reduction in exposure}
For a fixed vessel route and a stationary animal,
{the source mean-square pressure scales
as $v^6$ according to Eq.~(\ref{eq:SL}), while the transit
duration per unit distance scales as $v^{-1}$. Assuming
speed-independent propagation, the cumulative exposure
is therefore}
\begin{equation*}
Q(\mathbf{v})=
\frac{1}{v_{\mathrm{ref}}^6}
\int_0^L H(s)v(s)^5\,ds,
\end{equation*}
{where $H(s)=10^{G(s)/10}\geq 0$ is the
reference-speed acoustic weight. Since $v(s)\geq v_{\min}>0$,
the exposure reduction relative to constant speed satisfies}
\begin{equation}
\label{eq:bound}
\mathrm{SEL}(\bar v)-\mathrm{SEL}(\mathbf v)
\leq 50\log_{10}\!\left(\frac{\bar v}{v_{\min}}\right),
\end{equation}
where $\bar v=L/T_{\mathrm{ETA}}$.
{This bound is independent of the spatial
distribution of the acoustic field, with equality attained
only when the vessel travels at $v_{\min}$ throughout
the region contributing to acoustic exposure, up to sets
of zero measure.}
We evaluate broadband acoustic exposure by summing the contributions from individual frequency bands without auditory weighting, consistent with our previous decision-support study~\cite{venkateshwaran2025mute}. Hearing-group-specific auditory weighting can also be incorporated~\cite{southall2019marine}, although weighted exposure alone does not establish acoustic detection thresholds, behavioral responses or auditory injury criteria.

Let $L_a$ denote the total length of the route over which
the {acoustic exposure weight $H(s)$}
is positive.
{Attaining the bound in Eq.~(\ref{eq:bound})
requires sufficient voyage time to traverse this region
at $v_{\min}$, even when the remaining route is traversed
at $v_{\max}$. The resulting necessary feasibility
condition is}
\begin{equation}
\label{eq:timebudget}
\frac{L_a}{v_{\min}}+\frac{L-L_a}{v_{\max}}
\leq T_{\mathrm{ETA}}.
\end{equation}
{Acceleration constraints and the temporal
discretization of the speed profile may further restrict
the attainability of this theoretical bound.}

\subsection{Sensitivity to vessel speed}
{A perturbation in vessel speed modifies both
the local acoustic exposure and the spatial endpoints of all
subsequent voyage legs, introducing a nonlocal dependence
of cumulative exposure on the speed profile.} Let
$\Delta E_i=E(\ell_i)-E(\ell_{i-1})$ denote the
{integrated reference-speed acoustic weight
along leg $i$.} With consistent units of distance and time,
the {total exposure} is
\begin{equation*}
Q=v_{\mathrm{ref}}^{-6}\sum_i v_i^5\Delta E_i.
\end{equation*}
Since $\partial\ell_i/\partial v_k=\Delta t$ for $i\geq k$
and zero otherwise, {direct differentiation
yields}
\begin{equation}\label{eq:speedgrad}
\begin{aligned}
v_{\mathrm{ref}}^6\frac{\partial Q}{\partial v_k}
&=5v_k^4\Delta E_k+\Delta t\,v_k^5H(\ell_k)\\
&\quad+\Delta t\sum_{i=k+1}^{n}
v_i^5[H(\ell_i)-H(\ell_{i-1})],\\
\frac{\partial\mathrm{SEL}}{\partial v_k}
&=\frac{10}{Q\ln 10}\frac{\partial Q}{\partial v_k}.
\end{aligned}
\end{equation}
{The first term in the gradient of $Q$
captures the combined local effects of source strength
and transit duration per unit distance. The second and
third terms account for the displacement of the current
and subsequent leg boundaries, respectively. For a
constant-speed profile, these boundary contributions
reduce to a common terminal term, which cancels under
any distance-preserving perturbation satisfying
$\sum_k\delta v_k=0$. Consequently, the first-order
benefit of redistributing vessel speed between legs
is governed by the difference in their spatially
integrated acoustic weights.}

\subsection{Voyage objectives and constraints}
The fixed route of length $L$ is divided into $n$ equal-duration legs, $\Delta t=T_{\mathrm{ETA}}/n$, with distances $d_i=v_i\Delta t$. The total voyage fuel consumption is
\begin{equation}
\label{eq:fuel}
F(\mathbf{v}) = \sum_{i} \dot m(v_i)\,\Delta t = \sum_{i} \frac{d_i}{v_i}\,\dot m(v_i),
\end{equation}
where $\dot m$ is the fuel consumption rate. We estimate the resistance by combining the ITTC-1957 friction line~\cite{ittc2024cfd} with residuary resistance, resulting in an approximately cubic dependence of the required propulsion power on vessel speed. For a stationary whale, we first minimize $\mathcal J=\mathrm{SEL}$. The formulation is subsequently extended to account for fuel consumption and the acoustic exposure of multiple whales. For a prescribed voyage duration, the constrained optimization problem is expressed as
\begin{equation}
\label{eq:planning}
\begin{gathered}
\min_{\mathbf{v}}\ \mathcal{J}(\mathbf{v})
\qquad\text{subject to}\\
\sum_{i} v_i\,\Delta t=L,
\qquad v_{\min}\le v_i\le v_{\max},
\qquad a_{\min}\,\Delta t\le v_{i+1}-v_i\le a_{\max}\,\Delta t,
\end{gathered}
\end{equation}
where $a_{\min}\le0\le a_{\max}$ are the prescribed vessel-specific deceleration and acceleration limits. These constraints bound the speed variations between successive voyage legs without explicitly resolving continuous-time acceleration dynamics. A convex fuel consumption rate $\dot m$ makes constant speed the fuel minimum at fixed arrival time in Eq.~(\ref{eq:fuel}). Slowing near an animal requires faster travel elsewhere, creating the exposure--fuel trade-off.

\subsection{Gradient-based speed planning}
\label{sec:gradplan}
The differentiable exposure formulation enables efficient evaluation of the objective gradient with respect to the vessel-speed profile, accounting for the coupled effects of source strength, vessel trajectory, exposure duration and fuel consumption. These sensitivities are computed using automatic differentiation, with the precomputed acoustic fields reused throughout the optimization. After each Adam update~\cite{kingma2014adam}, we restore feasibility under the constraints in Eq.~(\ref{eq:planning}) as follows.
\begin{equation}
\label{eq:adam}
\mathbf{m}\leftarrow\beta_1\mathbf{m}+(1-\beta_1)\mathbf{g},\quad
\mathbf{s}\leftarrow\beta_2\mathbf{s}+(1-\beta_2)\mathbf{g}^{2},\quad
\mathbf{v}\leftarrow\mathcal R_{\mathcal{V}}\!\left(\mathbf{v}-\eta\,\frac{\hat{\mathbf{m}}}{\sqrt{\hat{\mathbf{s}}}+\epsilon}\right).
\end{equation}
In Eq.~(\ref{eq:adam}), $\mathbf g=\nabla_{\mathbf v}\mathcal J$, and $\hat{\mathbf m}$ and $\hat{\mathbf s}$ are the bias-corrected first and second moments. We use $\eta=0.25$, $\beta_1=0.9$, and $\beta_2=0.999$.

The repair $\mathcal R_{\mathcal V}$ has three steps. Let $\mathbf u$ denote the trial speed vector in Eq.~(\ref{eq:adam}). First, $\mathbf v\leftarrow\mathrm{clip}(\mathbf u-\delta,v_{\min},v_{\max})$, where the scalar shift $\delta$ solves the monotone equation $\sum_i\mathrm{clip}(u_i-\delta,v_{\min},v_{\max})=L/\Delta t$ by 60 bisection steps. This operation approximates the Euclidean projection onto the speed bounds and the distance constraint. Second, a forward sweep $v_{i+1}\leftarrow\mathrm{clip}\big(\mathrm{clip}(v_{i+1},v_i+a_{\min}\Delta t,v_i+a_{\max}\Delta t),v_{\min},v_{\max}\big)$ for $i=1,\dots,n-1$ is followed by a backward sweep $v_i\leftarrow\mathrm{clip}\big(\mathrm{clip}(v_i,v_{i+1}-a_{\max}\Delta t,v_{i+1}-a_{\min}\Delta t),v_{\min},v_{\max}\big)$ for $i=n-1,\dots,1$. Third, the projection of the first step is applied again. This last step preserves the acceleration limits because a uniform shift leaves speed differences unchanged, while clipping to a common box only reduces their magnitude. Together, these steps restore feasibility without computing a Euclidean projection onto the full constraint set.

We compare the resulting plans with dynamic programming (DP) on a grid of 41 speeds from 8 to 16 kn (0.2 kn spacing), with the state (distance, previous speed), distance quantized to multiples of 0.2 kn$\times\Delta t$, and every adjacent change checked against the acceleration limits, which span 20 or more grid increments here. Our genetic baseline, adapted from MUTE-DSS~\cite{venkateshwaran2025mute}, uses 1000 individuals over 150 generations. The DP result is a discrete benchmark. For the printed C1M1 data, $L/(0.2\,\mathrm{kn}\,\Delta t)\simeq6347.5$. An integer terminal index cannot represent this distance exactly. The nearest grid point differs by about 22 m. We therefore interpret the 0.008 dB difference between the two plans in light of the grid resolution.

When fuel consumption is incorporated into the objective, the componentwise normalization in Adam can generate approximately uniform speed increments across voyage legs. Such increments have a substantial component normal to the prescribed-distance constraint and are consequently suppressed by the feasibility-restoration procedure, reducing optimization efficiency. To reduce this effect, we replace $\mathbf g$ before the Adam update by the negative of the projection of $-\mathbf g$ onto the tangent cone of the distance constraint and the speed bounds at the current $\mathbf v$:
\begin{equation}
\label{eq:tangent}
\left(\mathbf{g}_{\mathcal{T}}\right)_i=-q_i,\qquad
q_i=
\begin{cases}
\nu-g_i, & v_{\min}<v_i<v_{\max},\\
\max(\nu-g_i,0), & v_i=v_{\min},\\
\min(\nu-g_i,0), & v_i=v_{\max},
\end{cases}
\qquad \sum_i q_i=0,
\end{equation}
where the scalar $\nu$ is found by bisection. Equation~(\ref{eq:tangent}) removes the gradient component normal to the distance constraint. A leg at a bound is released exactly when its reduced gradient points into the feasible interval, so $\mathbf g_{\mathcal T}=\mathbf 0$ only at a Karush--Kuhn--Tucker point for the distance and speed constraints alone. With no leg at a bound it reduces to $g_i-\frac1n\sum_kg_k$.

\subsection{Exposure and fuel consumption}
To characterize the competing objectives of acoustic exposure reduction and fuel efficiency, we adopt a normalized weighted-sum scalarization of the multi-objective voyage-planning problem:
\begin{equation}
\label{eq:weighted}
\mathcal{J}_w(\mathbf{v})=w\,\frac{\mathrm{SEL}(\mathbf{v})-\mathrm{SEL}_{\min}}{\mathrm{SEL}_{\max}-\mathrm{SEL}_{\min}}
+(1-w)\,\frac{F(\mathbf{v})-F_{\min}}{F_{\max}-F_{\min}},
\qquad 0\le w\le1.
\end{equation}
{The weighting parameter $w$ controls the
relative importance of the two objectives, ranging from
minimum-exposure planning ($w=1$) to minimum-fuel planning
($w=0$). A continuation strategy is employed by
progressively decreasing $w$ from unity to zero, using
the converged speed profile at each weighting parameter
to initialize the subsequent optimization.}
For $0<w<1$, global minima of Eq.~(\ref{eq:weighted})
correspond to supported Pareto-optimal solutions~\cite{das1997closer}; {the computed solutions
are therefore interpreted as numerical approximations
to the attainable exposure--fuel trade-off.}
{To complement the weighted-sum formulation
and explore potentially unsupported regions of the Pareto
front, we also employ an objective-constrained approach
in which acoustic exposure is minimized subject to a
prescribed fuel budget,}
\begin{equation}
\label{eq:fuelconstrained}
\min_{\mathbf{v}\in\mathcal{V}}\
\mathrm{SEL}(\mathbf{v})
\qquad \text{subject to} \qquad
F(\mathbf{v})\leq F_k.
\end{equation}
{With $\mathcal V$ denoting the feasible set in Eq.~(\ref{eq:planning}), the problems in Eq.~(\ref{eq:fuelconstrained}) are
solved over a sequence of fuel budgets using an augmented
Lagrangian formulation and projected descent with an
Armijo line search}~\cite{haimes1971bicriterion,miettinen1998nonlinear,nocedal2006numerical}.

\subsection{Environmental sensitivities and uncertainty}
\label{sec:uqmethod}
Changes in the environment affect transmission loss differently along the route and across frequency bands.
For a fixed speed plan and source model, let $w_b(u)$ be received mean-square pressure in band $b$ divided by total voyage exposure energy, so $\sum_b\int_0^{T_{\mathrm{ETA}}}w_b(u)\,du=1$. Differentiating the continuous expression in Eq.~(\ref{eq:SEL}) gives
\begin{equation}
\label{eq:selgrad}
\frac{\partial\,\mathrm{SEL}}{\partial\theta_k}
=-\sum_b\int_0^{T_{\mathrm{ETA}}}w_b(u)\,
\frac{\partial\,\mathrm{TL}_b\left(\mathbf{x}(u);\boldsymbol{\theta}\right)}{\partial\theta_k}\,du.
\end{equation}
Equation~(\ref{eq:selgrad}) gives the environmental sensitivity of SEL as the negative of the exposure-weighted mean of the local transmission-loss sensitivities. For the interpolation in Eq.~(\ref{eq:G}), the band sum precedes spatial interpolation. Let $\alpha_{bk}$ denote the fraction of the reference-speed intensity in band $b$ at node $k$. The corresponding nodal derivative is
\begin{equation}\label{eq:nodal}
\nabla_{\boldsymbol\theta}G_k=-\sum_b\alpha_{bk}\nabla_{\boldsymbol\theta}\mathrm{TL}_{bk}.
\end{equation}
Linear interpolation of Eq.~(\ref{eq:nodal}) with the same spatial weights as $G$ gives the derivative of the interpolated level. Integrating this derivative with the normalized local energy weights gives the exposure sensitivity. For environmental covariance $\boldsymbol\Sigma_\theta$, the first-order exposure variance is
\begin{equation}
\label{eq:selvar}
\sigma^{2}_{\mathrm{SEL}}\approx\mathbf{g}_\theta^{\mathsf T}\boldsymbol{\Sigma}_\theta\,\mathbf{g}_\theta,
\qquad \mathbf{g}_\theta=\nabla_{\boldsymbol{\theta}}\mathrm{SEL}.
\end{equation}
We form $\mathbf g_\theta$ in Eq.~(\ref{eq:selvar}) using one forward-mode pass per environmental parameter. Section~\ref{sec:twinuq} tests the local estimate against finite perturbations and three-dimensional Monte Carlo solves.

For two fixed plans $A$ and $B$ evaluated in the same environment, let $\Delta_{AB}=\mathrm{SEL}_A-\mathrm{SEL}_B$. With $\mathbf g_A$ and $\mathbf g_B$ denoting their environmental gradients, Eq.~(\ref{eq:selvar}) gives
\begin{equation}\label{eq:pairvar}
\sigma_{\Delta_{AB}}^2\simeq
(\mathbf g_A-\mathbf g_B)^{\mathsf T}\boldsymbol\Sigma_\theta
(\mathbf g_A-\mathbf g_B).
\end{equation}
Equation~(\ref{eq:pairvar}) explains why large uncertainties in the two exposures can have little effect on their difference. For a stationary animal, a stronger result follows directly from Eq.~(\ref{eq:SL}). Over the common contributing region $S$, the ratio $Q_A/Q_B$ is a weighted average of $(v_A/v_B)^5$ with nonnegative weights proportional to $H(s)v_B(s)^5$. Thus, for $r(s)=v_A(s)/v_B(s)$,
\begin{equation}\label{eq:pairbound}
50\log_{10}\inf_{s\in S}r(s)
\le\Delta_{AB}\le
50\log_{10}\sup_{s\in S}r(s).
\end{equation}
When the speed ratio is constant over $S$, both limits in Eq.~(\ref{eq:pairbound}) coincide. The difference then depends only on the speed ratio, even when the environment changes the absolute exposure substantially.

\subsection{Receding-horizon speed optimization for moving receivers}
\label{sec:closedloop}
For moving whales, DIVE reoptimizes the remaining voyage every 30 min using updated estimates of each pod position and a 60 min forecast. For each leg, we tabulate the reference-speed level $G$ of Sec.~\ref{sec:exposure} at 500 m intervals along the route using the predicted position of each animal at the leg midpoint and a planning receiver depth of 10 m. Each leg therefore has its own acoustic profile along the route.

For the initial optimization, we divide the remaining route into segments of length $\Delta s$ and use the reciprocal speed, or pace, $w_k=1/u_k$. Measured from the current vessel position and time, the passage time at distance $s$ and the remaining arrival-time constraint are
\begin{equation}\label{eq:pace}
t(s)=\int_0^s w(\xi)\,d\xi,\qquad
\sum_k w_k\Delta s=T_{\mathrm{rem}}.
\end{equation}
Let $H_j(s,t)$ denote the reference-speed intensity for the predicted position of whale $j$. Substituting Eq.~(\ref{eq:pace}) into Eq.~(\ref{eq:SEL}) gives the continuous remaining exposure integral
\begin{equation}\label{eq:moving}
Q_{j,\mathrm{rem}}=v_{\mathrm{ref}}^{-6}
\int_0^{L_{\mathrm{rem}}}H_j(s,t(s))w(s)^{-5}\,ds.
\end{equation}
Equation~(\ref{eq:moving}) shows how a speed change shifts the time at which the vessel encounters each whale. For the pace calculation we use segment averages obtained from Eq.~(\ref{eq:Eint}) and interpolate the acoustic tables linearly in time between legs. Projected Adam runs from three starts (uniform pace, a pace proportional to the local level, and a random pace) for 250 steps. The best solution is mapped to the time legs, repaired and refined using 125 steps of the time-leg Adam of Sec.~\ref{sec:gradplan} with the exact leg integral. We retain the plan with the lower objective evaluated using the exact integral.

The first leg is also limited to $[v_0+a_{\min}\Delta t,\,v_0+a_{\max}\Delta t]$ from the current speed $v_0$. Because the first leg has different speed limits, the third repair step no longer guarantees the limit between legs 1 and 2, so the clamp of the first leg, the sweeps and the projection alternate 12 times. In 3000 randomly generated replanning problems this left an acceleration violation in 3 cases, each below $10^{-4}$ kn, and the distance was always met exactly. If the remaining time falls to 1.02 times the minimum needed at $v_{\max}$ or below, or less than 2 km of route remains, the remaining time is reset to 1.02 times that minimum (at least 0.05 h), allowing for a delayed arrival.

For $N_a$ whales with predicted exposure levels $\mathrm{SEL}_j$, we compare two objectives,
\begin{equation}\label{eq:animals}
\mathcal J_{\mathrm{mean}}=\frac{1}{N_a}\sum_j\mathrm{SEL}_j,\qquad
\mathcal J_{\mathrm{max}}=\tau\ln\sum_j\exp(\mathrm{SEL}_j/\tau).
\end{equation}
The first objective in Eq.~(\ref{eq:animals}) follows MUTE-DSS. Averaging levels in decibels gives the level of the geometric mean of the individual exposure energies. A decrease in this mean can therefore coincide with an increase for an individual whale. The second objective exceeds the largest predicted SEL by at most $\tau\ln N_a$, with $\tau=0.5$ dB. We compare both objectives with a fixed ECHO slowdown. Each paired simulation uses the same random streams for the whale tracks and background traffic.

We test three additional objectives in Sec.~\ref{sec:policies}. The first uses the level of the mean exposure energy,
\begin{equation*}
\mathcal J_{\mathrm E}=10\log_{10}\big(N_a^{-1}\sum_j10^{\mathrm{SEL}_j/10}\big).
\end{equation*}
This objective gives greater weight to highly exposed whales than $\mathcal J_{\mathrm{mean}}$ does. The second penalizes increases relative to the predicted exposure under the ECHO slowdown,
\begin{equation*}
\mathcal J_{\mathrm{pen}}=\mathcal J_{\mathrm{mean}}+\lambda\sum_j\max(0,\mathrm{SEL}_j-\mathrm{SEL}_j^{\mathrm{ECHO}})^2,
\qquad \lambda=1~\mathrm{dB}^{-1}.
\end{equation*}
The third accounts for the exposure $E_{j,\mathrm{past}}$ already received by each whale from the vessel. At each update, we combine past exposure and predicted remaining exposure in linear units before computing the mean of the individual levels,
\begin{equation*}
\mathrm{SEL}_{j,\mathrm{total}}=10\log_{10}\big(10^{\mathrm{SEL}_j/10}+E_{j,\mathrm{past}}/T_{\mathrm{ref}}\big).
\end{equation*}
With $K$ forecast members per pod instead of one draw, every member is a receiver and the objective averages over them.

\section{Numerical assessment and Salish Sea application}\label{sec:5}
We assess the proposed framework through a sequence of numerical investigations of increasing physical and operational complexity. We first consider a stationary whale in Boundary Pass (C1M1) to identify acoustically sensitive voyage segments, verify the optimized exposure against the analytical bound and characterize the associated exposure--fuel trade-off. We subsequently examine the influence of environmental variability on absolute acoustic exposure and the relative performance of prescribed speed profiles. Finally, we consider five moving whales and vessel traffic (C1M2) to evaluate the effectiveness of receding-horizon speed optimization under uncertain animal trajectories, evolving sensor observations and navigational constraints.

\subsection{Acoustic field and sensitivity to vessel speed}
\label{sec:twin}
In case C1M1~\cite{venkateshwaran2025mute}, the 208.8 m open-hatch general cargo vessel \emph{Star Kirkenes} travels 285,928.7 m (154.389 nautical miles) from Vancouver. We use the JOMOPANS-ECHO class ``other'' and divide the route into 100 legs with speeds between 8 and 16 kn. We retain the mean speed of the original C1M1 voyage, which covered 156.91 nautical miles in 12.36 h. For the present route, this gives a travel time of 12.1614 h and a mean speed of $\bar v=12.695$ kn. Equation~(\ref{eq:bound}) therefore gives a maximum reduction of 10.027 dB. We place a stationary whale at a depth of 1 m in Boundary Pass and use GEBCO 2020 bathymetry~\cite{gebco2020grid,weatherall2015new}, August sound-speed profiles from SalishSeaCast~\cite{soontiens2016storm,soontiens2017modelling} and a sandy seabed. For these parameters, Eq.~(\ref{eq:timebudget}) permits at most 40.2 nautical miles at 8 kn if the remaining distance is covered at up to 16 kn. The acoustic field extends 15 km from the whale; Sec.~\ref{sec:verify} shows that extending it to 50 km does not change the attainment of the theoretical bound.

\begin{figure*}[tbp]
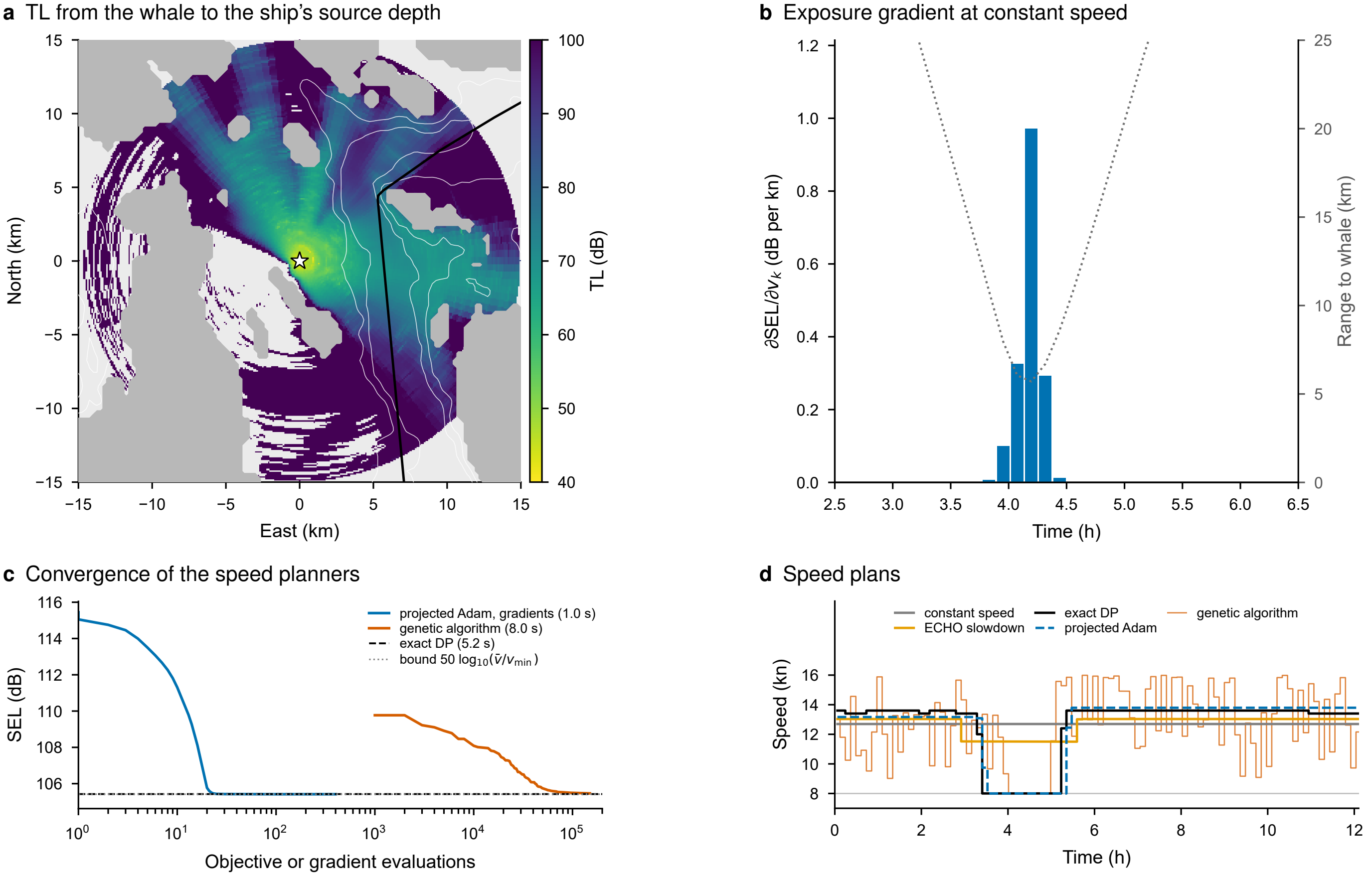

\centering
\pnl{81mm}{a}{TL from the whale to the ship's source depth}{panels/twin_map.pdf}\hfill
\pnl{81mm}{b}{Exposure gradient at constant speed}{panels/twin_grad.pdf}\\[2mm]
\pnl{81mm}{c}{Convergence of the speed planners}{panels/twin_conv.pdf}\hfill
\pnl{81mm}{d}{Speed plans}{panels/twin_plans.pdf}
\caption{Salish Sea case C1M1. (a) Reciprocal 1 kHz TL at ship-source depth; star marks the whale, black the route, gray land, and white isobaths. (b) Exposure sensitivity to leg speed and whale range. (c) Planner convergence; ``projected Adam'' uses the feasibility repair of Sec.~\ref{sec:gradplan}. (d) Speed profiles. The bound and discretized benchmark are nearly coincident.}
\label{fig:twin}
\end{figure*}

A reciprocal three-dimensional solution from the whale supplies TL at the ship's 6 m source depth on 180 bearings ($0$--$358^\circ$ at $2^\circ$ spacing) and 150 ranges from 0.1 to 15 km (Fig.~\ref{fig:twin}a). We reuse this incoherent field across the 30 decidecade bands of the exposure sum, from 12.6 Hz to 10 kHz, with frequency-independent per-wavelength seabed reflection, adding Francois--Garrison absorption along slant range~\cite{francois1982sound}. Its use below 200 Hz extrapolates beyond the frequency range stated in that study. This broadband approximation retains fixed beam regularization and neglects coherent interference, while the slant-range absorption correction approximates the actual multipath propagation distances.

\begin{figure*}[tbp]
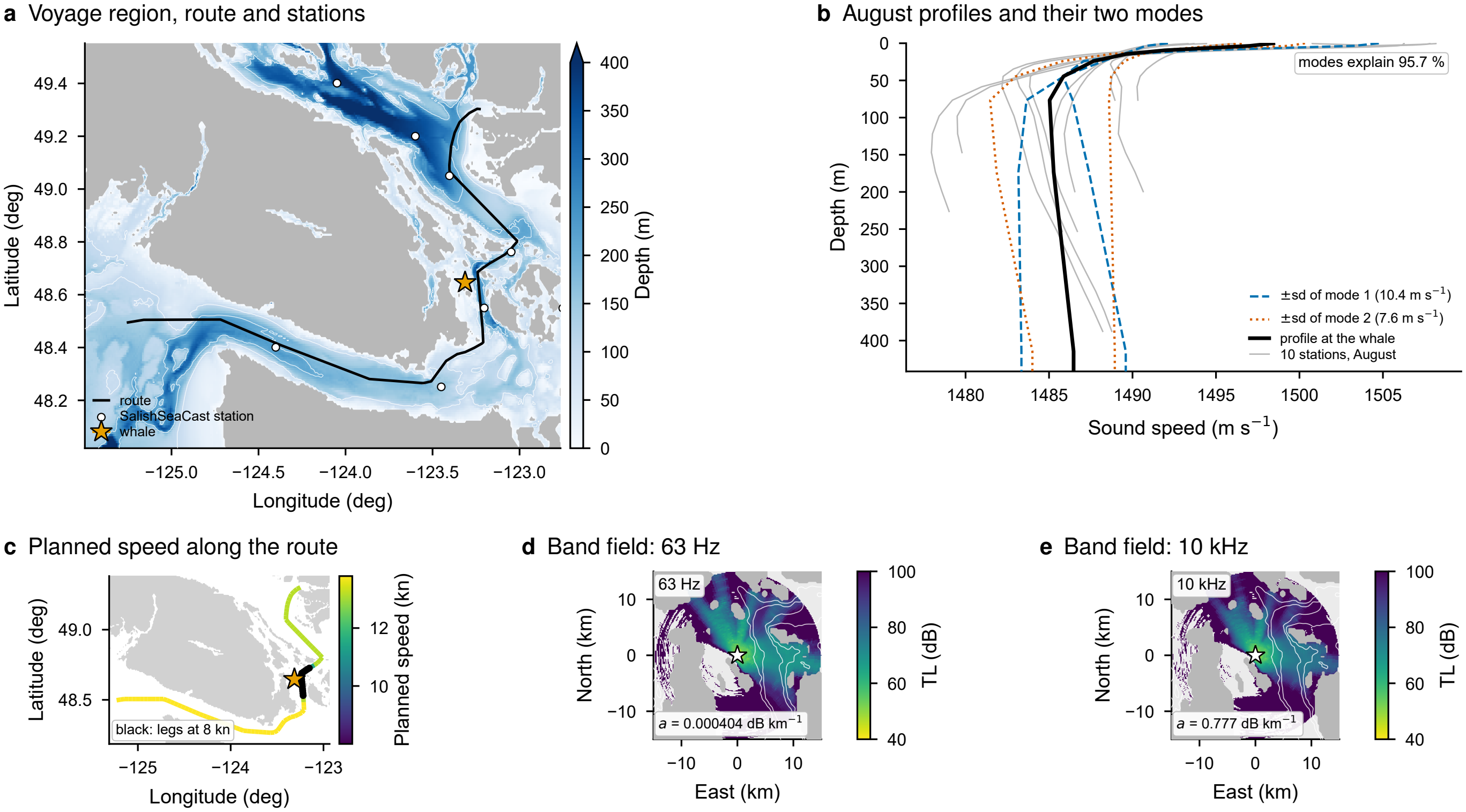

\centering
\pnl{81mm}{a}{Voyage region, route and stations}{panels/twin_region.pdf}\hfill
\pnl{81mm}{b}{August profiles and their two modes}{panels/twin_ssp.pdf}\\[2mm]
\pnl{53.5mm}{c}{Planned speed along the route}{panels/twin_speedroute.pdf}\hfill
\pnl{53.5mm}{d}{Band field: 63 Hz}{panels/twin_band_low.pdf}\hfill
\pnl{53.5mm}{e}{Band field: 10 kHz}{panels/twin_band_high.pdf}
\caption{Salish Sea environment and acoustic fields for C1M1. (a) Bathymetry, route, whale position and ten SalishSeaCast stations. (b) August profiles at the stations (gray) and the whale (black), with one standard deviation of variation in each of the first two modes. (c) Optimized speed along the route. Black indicates 8 kn. (d), (e) Reciprocal fields at 63 Hz and 10 kHz with frequency-dependent absorption. Gray denotes land and white lines mark the 100 and 200 m isobaths.}
\label{fig:twinenv}
\end{figure*}

Frequency bands below 708 Hz carry 87 percent of the constant-speed exposure, and the 50--300 Hz bands 53 percent, where wavelengths of 5--30 m are comparable to the 1 m and 6 m depths of animal and source. We test the approximation at those frequencies in Sec.~\ref{sec:twinuq}. The field and five environmental derivatives take 50 s. Figure~\ref{fig:twinenv} shows the region and the sound-speed profiles at the ten stations, together with the absorption-corrected acoustic fields at 63 Hz and 10 kHz, where absorption adds 0.006 and 11.7 dB at 15 km. Table~\ref{tab:params} summarizes the case parameters.

\begin{table*}[tbp]
\centering
\caption{Case and solver parameters.}
\label{tab:params}
\small
\begin{tabular}{p{0.2\textwidth}p{0.74\textwidth}}
\hline
Vessel & \emph{Star Kirkenes}, 208.8 m, JOMOPANS-ECHO class ``other''; 8--16 kn; acceleration limits $-33.0$ and $+36.6$ kn h$^{-1}$ \\
Case C1M1 & Route 154.389 nautical miles, arrival time 12.1614 h, 100 legs of 7.30 min; stationary animal at 1 m depth \\
Case C1M2 & Twin-planned route of 154.64 nautical miles, arrival time 12.36 h, 100 legs; five animals initialized from the August density between Haro Strait and Boundary Pass; 12.9 h in the initial 25 voyages, then to arrival in the separate 50-voyage study, 30 s ticks \\
ECHO slowdown & Hand-digitized Haro Strait--Boundary Pass polygon, active June--October; 11.5 kn for class ``other'' (14.5 kn for container, vehicle and cruise ships); outside the polygon one constant speed that meets the arrival time; then the repair of Sec.~\ref{sec:gradplan} \\
3-D field (C1M1) & Reciprocal from the animal, 1 kHz, incoherent; $101\times179$ beams, 50 m step; 180 bearings $\times$ 150 ranges to 15 km; fluid sand seabed; reused across bands with slant-range absorption \\
Nx2D atlas (C1M2) & 88 source points about 4 km apart along the shipping corridor; 24 bearings, 15 km; coherent, 201 beams, every one of the 30 bands; elastic seabed; regional August sound speed; Francois--Garrison absorption \\
Planners & Adam, $\eta=0.25$, 400 steps; grid-based DP on 41 speeds (0.2 kn); genetic algorithm 1000 individuals $\times$ 150 generations; closed loop: replan every 30 min, 3 starts $\times$ 250 steps, 60 min single-draw forecasts \\
Hidden truth (C1M2) & TL mismatch field, nominal 3 dB; per-vessel source-level bias, 4 dB; hydrophone measurement noise \\
\hline
\end{tabular}
\end{table*}

\subsection{Verification of the gradient and of the spatial integration}
\label{sec:verify}
\begin{figure*}[tbp]
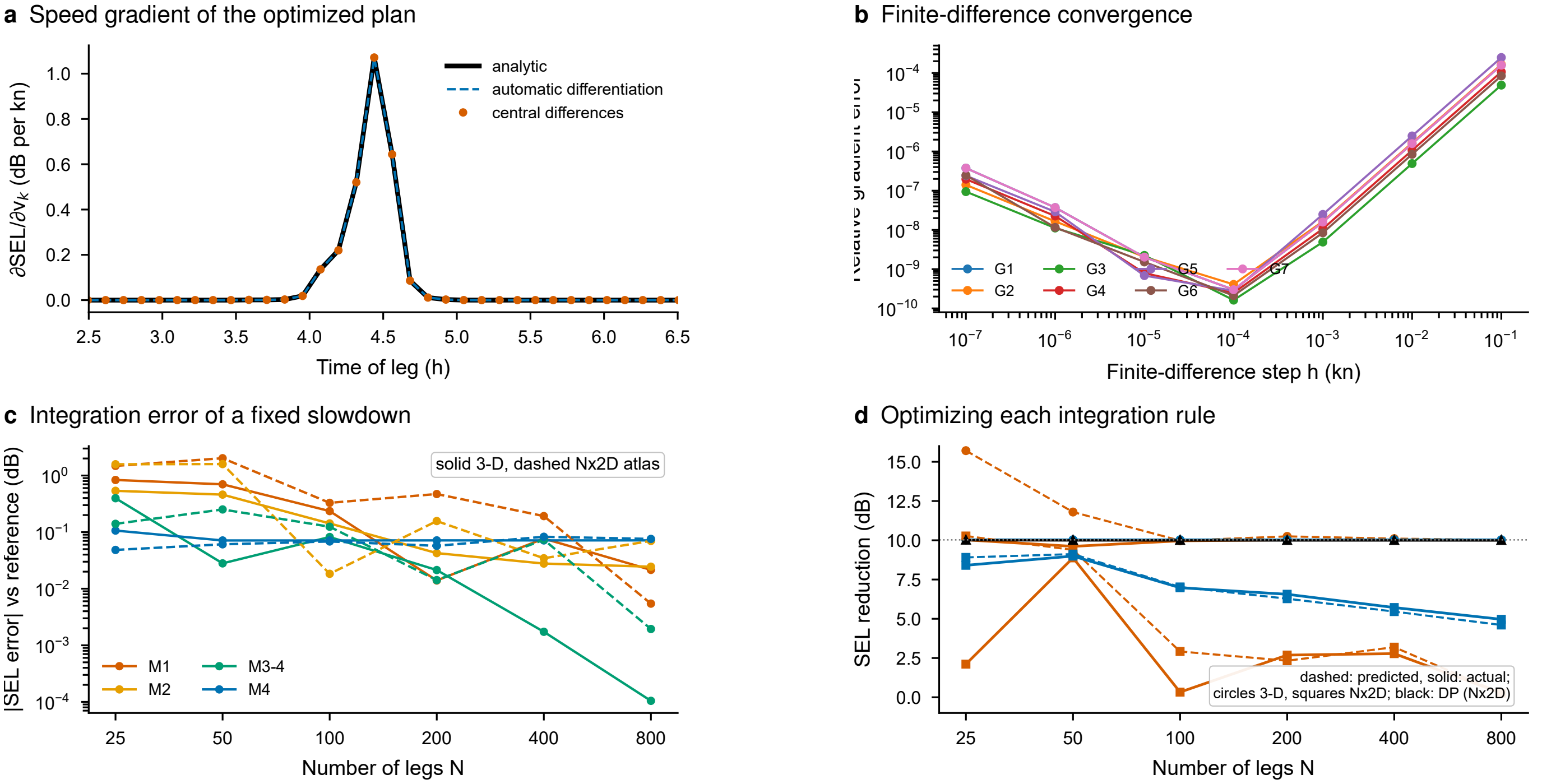

\centering
\pnl{81mm}{a}{Speed gradient of the optimized plan}{panels/rv_grad_legs.pdf}\hfill
\pnl{81mm}{b}{Finite-difference convergence}{panels/rv_grad_fd.pdf}\\[2mm]
\pnl{81mm}{c}{Integration error of a fixed slowdown}{panels/rv_int_error.pdf}\hfill
\pnl{81mm}{d}{Optimizing each integration rule}{panels/rv_int_opt.pdf}
\caption{Verification in C1M1. (a) Gradient of SEL with respect to each leg speed for the optimized plan: Eq.~(\ref{eq:speedgrad}), automatic differentiation and central differences ($h=10^{-4}$ kn). (b) Relative $L_2$ difference between central differences and the analytical gradient for the seven test profiles. (c) Absolute error of a fixed slowdown relative to 5 m sub-steps: M1 midpoint, M2 trapezoid, M3-4 four interior points, M4 exact integral on the 500 m route grid; solid, three-dimensional field; dashed, Nx2D atlas. (d) Reduction predicted by the objective that was optimized (dashed) and achieved under the reference (solid) for the midpoint rule (M1) and the exact integral (M4); black triangles, dynamic programming on the atlas; dotted, the bound.}
\label{fig:verify}
\end{figure*}

We verified the analytical gradient formulation in Eq.~(\ref{eq:speedgrad}) for seven cases: constant speed, a sinusoidal profile, a random feasible profile, the tenth Adam iterate, the optimized plan with legs at both speed bounds, a fuel-weighted objective and a prescribed moving whale. An implementation of Eq.~(\ref{eq:speedgrad}) evaluated independently using the tabulated $G$ agrees with automatic differentiation of the planner's objective to a relative error of $10^{-14}$ in every case (Fig.~\ref{fig:verify}a). Central differences converge to the same gradient, with relative errors of $2\times10^{-10}$ to $4\times10^{-10}$ at a step of $10^{-4}$ kn, and degrade at smaller steps through rounding (Fig.~\ref{fig:verify}b). Derivatives along 60 random feasible directions, which preserve the arrival time and are one-sided where a speed bound is active, agree with finite differences to about $10^{-10}$ dB per kn. At constant speed the boundary-displacement term of Eq.~(\ref{eq:speedgrad}) is the same for every leg, to $2\times10^{-17}$ dB per kn, so it cancels for any perturbation that preserves the arrival time.

We next assess the accuracy of five spatial integration schemes against a reference solution evaluated using 5 m substeps: one midpoint, the trapezoidal rule, four interior points, the exact integral of Eq.~(\ref{eq:Eint}) on the 500 m route grid, and the same on a 5 m grid. At constant speed with the three-dimensional field, the midpoint rule is in error by $+1.28$, $-0.32$ and $-0.01$ dB with 25, 100 and 800 legs, and the trapezoidal rule by $-8.2$, $-0.15$ and $-0.01$ dB; for a fixed slowdown the midpoint errors are $-0.84$, $-0.24$ and $-0.02$ dB (Fig.~\ref{fig:verify}c). At constant speed, the exact integral on the 500 m grid differs from the reference by $-0.07$ dB at every $N$ ($-0.11$ dB for the slowdown with 25 legs). This residual is the linear interpolation of $G$ between route nodes: grids of 1000, 500, 250, 125 and 62.5 m give $-0.18$, $-0.07$, $-0.03$, $-0.01$ and $-0.003$ dB, and a separate field solved on $1^\circ\times50$ m changes the constant-speed exposure by 0.005 dB. These results demonstrate that analytical leg integration effectively decouples exposure-integration accuracy from the temporal discretization of the vessel-speed profile, with the remaining error governed primarily by spatial acoustic-field resolution.

The consequences of spatial integration errors become more pronounced when the approximate integral is used directly as the optimization objective, allowing the optimizer to exploit quadrature errors. With 25 legs, the plan optimized on the midpoint objective predicts a reduction of 15.7 dB, above the 10.03 dB bound, and achieves 10.0 dB under the reference (Fig.~\ref{fig:verify}d). With 100 legs, moving the whale along the route by fractions of a leg changes the predicted reduction of the midpoint plan from 9.3 to 11.2 dB, while the reduction it achieves stays at 9.95--10.03 dB. In this smooth incoherent field the midpoint rule therefore misreports the benefit without changing the plan much. The coherent Nx2D atlas of the closed-loop study has interference fringes shorter than a leg. There, the midpoint plan predicts 10.3 dB and achieves 2.1 dB with 25 legs, and predicts 2.9 dB and achieves 0.3 dB with 100 legs. In an earlier comparison on a coherent field, midpoint sampling predicted a 10.8 dB reduction for a plan that achieved 6.0 dB under spatial integration. We therefore compare all plans using the integrated exposure. On the same atlas the time-leg Adam of Sec.~\ref{sec:gradplan} also stalls with the exact integral, at 8.5 dB with 100 legs and 5.0 dB with 800, whereas dynamic programming reaches 10.0 dB at every $N$ and the pace-based solver of Sec.~\ref{sec:closedloop} 9.0--9.8 dB; this is why the closed-loop planner starts in pace.

To test whether the bound is attained only because the stored field ends at 15 km, we solved the same reciprocal field to 50 km and truncated it at 5--50 km (Fig.~\ref{fig:scaling}a). The route passes no closer than 5.66 km to the whale, and 96, 99.6 and 99.9 percent of the constant-speed exposure energy is received within 7.5, 10 and 15 km. Extending the field from 15 to 50 km raises the constant-speed exposure by 0.005 dB. The plan optimized on the 15 km field retains a reduction of 10.009 dB, and re-optimizing with each extent of at least 10 km reaches the bound of 10.027 dB. In C1M1 the bound is therefore attained because the exposure is concentrated within about 10 km of closest approach, not because the field is truncated.

At constant speed, the magnitude of the exposure sensitivity exceeds 0.01 dB per knot on only five of the 100 legs. It reaches 0.97 dB per knot when the ship is 5.7 km from the whale (Fig.~\ref{fig:twin}b). The localization of the gradient in Fig.~\ref{fig:twin}b is consistent with Eq.~(\ref{eq:speedgrad}). At constant speed, the legs with the largest integrated energy offer the greatest reduction for a small transfer of travel time from quieter legs.

\subsection{Gradient-based speed planning}
\label{sec:speedopt}
At constant speed, the whale receives an exposure of 115.444 dB re 1 $\mu$Pa$^2$ h. Starting from this plan, Adam with feasibility repair comes within 0.1 dB of the dynamic-programming benchmark in 22 steps and 0.01 dB in 25 (Fig.~\ref{fig:twin}c). Its 400 steps take 1.0 s and finish at 105.417 dB, versus 105.425 dB on the discrete speed grid. The genetic algorithm requires 79,000 evaluations to reach 0.1 dB and finishes at 105.463 dB, 0.038 dB above the benchmark, after 150,000 evaluations in 8.0 s. Table~\ref{tab:comparison} compares the complete runs. An objective evaluation and a gradient evaluation require different amounts of work, so iteration counts alone do not measure the computational savings. Sequential quadratic programming (SLSQP) with the same gradient achieves a reduction of 10.027 dB in 0.67 s. Projected Adam with central-difference gradients reaches the same plan in 17 s, because each gradient then costs 200 objective evaluations. Over 20 seeds the genetic algorithm reaches a median reduction of 9.93 dB.
\begin{table}[tbp]\centering
\caption{Stationary whale in C1M1. Reductions are relative to constant speed. Times exclude compilation and use the stored acoustic field.}\label{tab:comparison}
\begin{tabular}{lrrr}\hline
Plan & SEL (dB re 1 $\mu$Pa$^2$ h) & Reduction (dB) & Time (s)\\\hline
Constant speed &115.444&0&--\\
ECHO slowdown &113.30&2.14&--\\
Genetic algorithm &105.463&9.981&8.0\\
Grid-based DP &105.425&10.019&5.2\\
Adam, finite differences &105.417&10.027&17\\
SLSQP, analytical gradient &105.417&10.027&0.67\\
Gradient method &105.417&10.027&1.0\\\hline
\end{tabular}\end{table}

The gradient plan holds 8 kn for 1.8 h near closest approach and about 13 kn elsewhere (Fig.~\ref{fig:twin}d), with the slowest legs concentrated in Boundary Pass (Fig.~\ref{fig:twinenv}c). Its 10.027 dB reduction matches Eq.~(\ref{eq:bound}) within $10^{-7}$ dB using unrounded run values. The plan reaches the bound because nearly all the exposure occurs while the ship travels at the minimum speed. The grid-based plan gives 10.019 dB reduction. The genetic plan oscillates and consumes 0.30 t more fuel. Compared to our voluntary slowdown baseline based on the Enhancing Cetacean Habitat and Observation (ECHO) program~\cite[p.~8]{vfpa2023echo}, which gives 113.30 dB in this case, the gradient plan reduces exposure by 7.9 dB for an additional 0.50 t, or 5.8 percent, of fuel.

The acceleration limits of $-33.0$ and $+36.6$ kn h$^{-1}$ give adjacent-leg bounds of $-4.013$ and $+4.451$ kn over 7.30 min. The speed-up limit is active on one leg; the largest deceleration is $-3.34$ kn. Omitting the forward--backward clamp violates the limit from step 53 and gives a final $+5.77$ kn jump, but changes exposure by less than $10^{-4}$ dB. Enforcing the acceleration limit changes the return to cruise speed after closest approach, where these speed changes contribute little exposure.

\begin{figure*}[tbp]
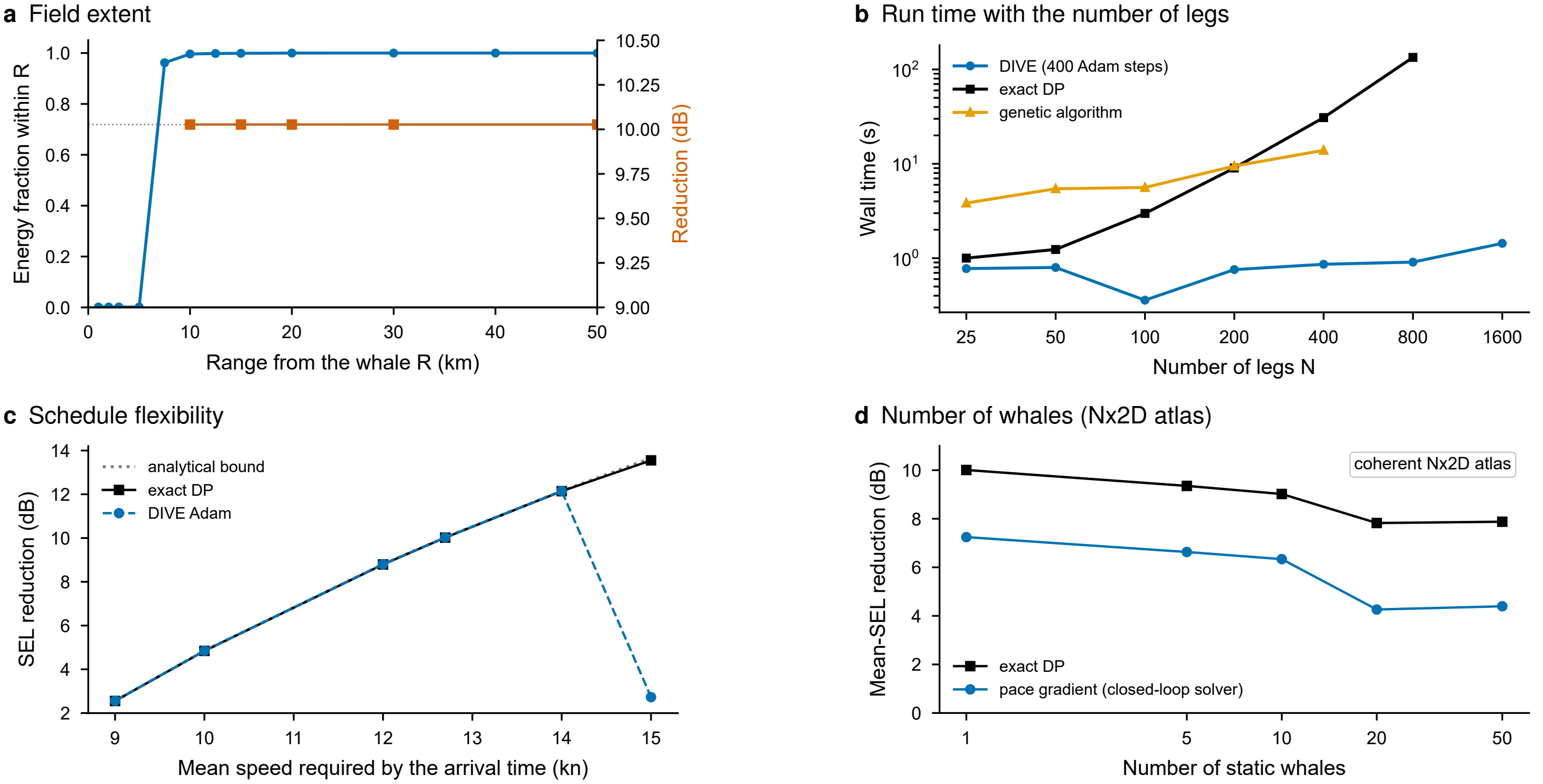

\centering
\pnl{81mm}{a}{Field extent}{panels/rv_extent.pdf}\hfill
\pnl{81mm}{b}{Run time with the number of legs}{panels/rv_opt_time.pdf}\\[2mm]
\pnl{81mm}{c}{Schedule flexibility}{panels/rv_opt_flex.pdf}\hfill
\pnl{81mm}{d}{Number of whales (Nx2D atlas)}{panels/rv_opt_animals.pdf}
\caption{Field extent and optimizer scaling. (a) Fraction of the constant-speed exposure energy received within range $R$ of the whale (blue) and reduction of the re-optimized plan with the field truncated at $R$ (red); dotted, the bound. (b) Wall time of the gradient method, dynamic programming and the genetic algorithm. (c) Reduction against the mean speed required by the arrival time. (d) Mean-SEL reduction for 1--50 stationary whales on the coherent Nx2D atlas.}
\label{fig:scaling}
\end{figure*}

The cost of the gradient method grows slowly with the number of legs (Fig.~\ref{fig:scaling}b). From 25 to 1600 legs it took 0.4--1.4 s and always reached 10.027 dB. In the same sweep, dynamic programming took 1.0, 3.0, 31 and 134 s with 25, 100, 400 and 800 legs. The genetic algorithm fell 0.05, 0.20 and 1.98 dB short of the benchmark with 100, 200 and 400 legs. When the arrival time requires a mean speed of 9--14 kn, the gradient method attains the bound of Eq.~(\ref{eq:bound}), 2.56--12.15 dB (Fig.~\ref{fig:scaling}c). At 15 kn little time remains for a slowdown, the repaired plan stalls at 2.7 dB, and dynamic programming reaches 13.55 dB of a 13.65 dB bound. On the coherent Nx2D atlas the gradient method is also less reliable: for 1--50 stationary whales, the pace-based closed-loop solver gives 7.2--4.3 dB against 10.0--7.8 dB for dynamic programming (Fig.~\ref{fig:scaling}d). The gradient method reached the bound for the nominal C1M1 schedule. Dynamic programming achieved larger reductions on the coherent atlas and under the tightest schedule.

\begin{figure*}[tbp]
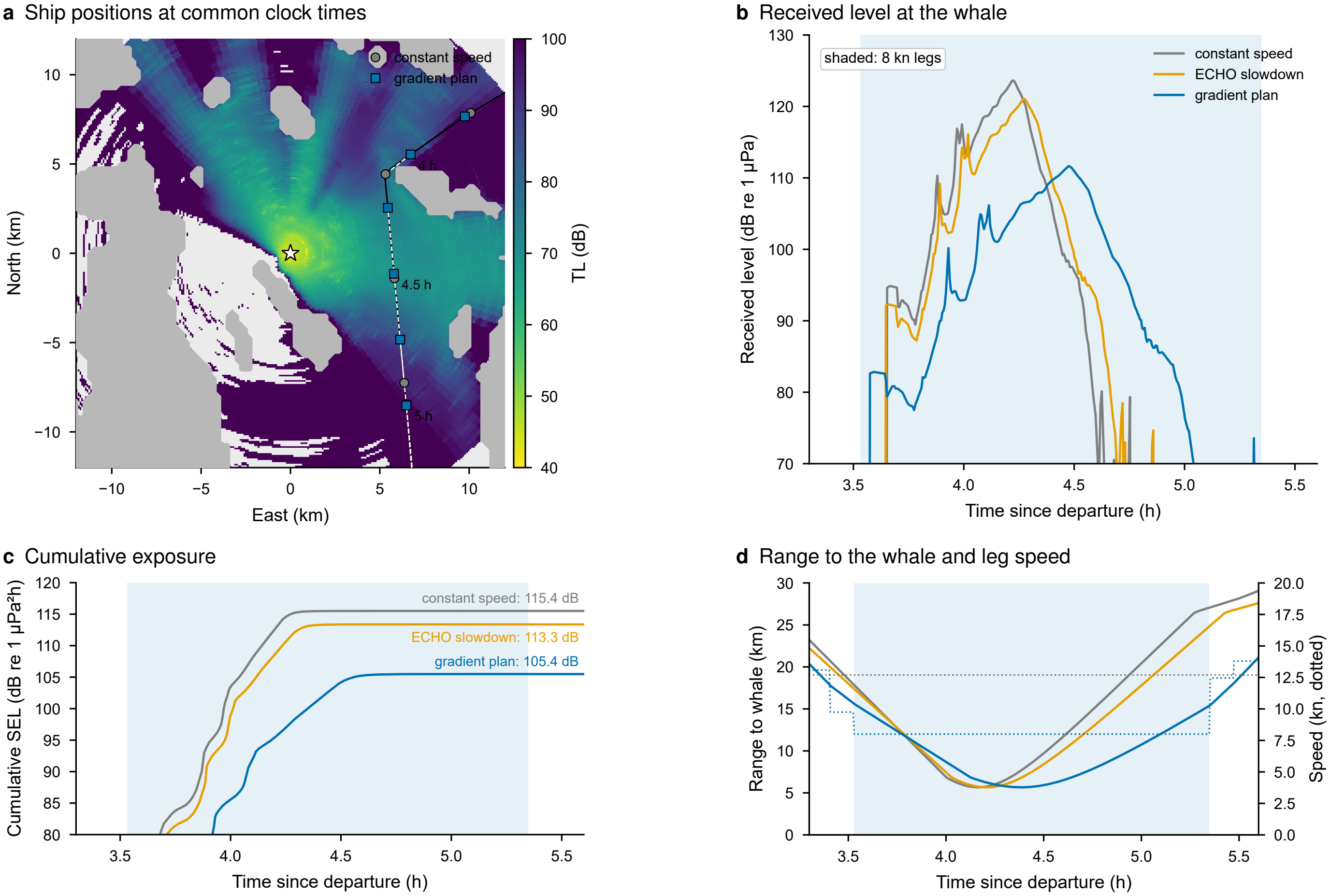

\centering
\pnl{81mm}{a}{Ship positions at common clock times}{panels/twin_ops_map.pdf}\hfill
\pnl{81mm}{b}{Received level at the whale}{panels/twin_ops_rl.pdf}\\[2mm]
\pnl{81mm}{c}{Cumulative exposure}{panels/twin_ops_cum.pdf}\hfill
\pnl{81mm}{d}{Range to the whale and leg speed}{panels/twin_ops_range.pdf}
\caption{Passage near the whale under constant speed, the ECHO slowdown and the optimized plan. (a) Vessel positions at 15 min intervals from 3.5 to 5.5 h after departure. Dashed lines connect simultaneous positions. (b) Broadband received level. (c) Cumulative SEL. (d) Range to the whale (solid) and vessel speed (dotted). Shading marks travel at 8 kn under the optimized plan. The stored field extends to 15 km.}
\label{fig:twinops}
\end{figure*}

To examine how exposure accumulates during the passage, we replayed each plan at 20 s intervals using the stored field (Fig.~\ref{fig:twinops}). The gradient plan reaches the 8 kn legs before closest approach, so the ship lags the constant-speed ship near the whale and recovers the time afterwards. The peak received level falls from 123.6 dB re 1 $\mu$Pa at constant speed and 121.1 dB under the ECHO slowdown to 111.7 dB, and exposure then accumulates over a longer but quieter passage. The replayed exposures reproduce the leg-integrated values of Sec.~\ref{sec:speedopt} within 0.08 dB.

\subsection{The exposure--fuel trade-off}
\label{sec:front}
\begin{figure*}[tbp]
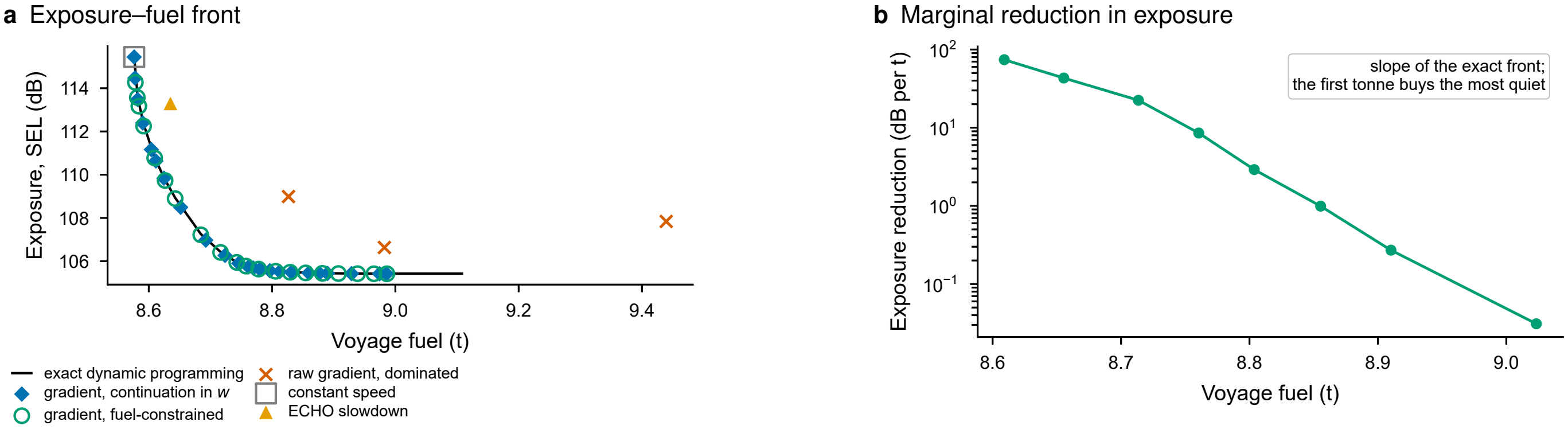

\centering
\pnl{81mm}{a}{Exposure--fuel front}{panels/pareto_front.pdf}\hfill
\pnl{81mm}{b}{Marginal reduction in exposure}{panels/pareto_price.pdf}
\caption{Exposure--fuel trade-off at fixed arrival time. (a) Discretized dynamic-programming benchmark, tangent-gradient continuation, and fuel-constrained solutions; crosses denote dominated raw-gradient runs. Constant-speed and ECHO plans provide references. (b) Exposure reduction per additional tonne along the benchmark sweep.}
\label{fig:front}
\end{figure*}

Figure~\ref{fig:front} shows how the fuel required for a further reduction in exposure increases as the vessel approaches the minimum exposure. For the 21 weights considered, dynamic programming gives exposures of 105.43--114.81 dB and fuel consumption of 8.578--9.108 t. Each calculation takes 2.3--5.2 s on the laptop CPU. Starting from the minimum fuel consumption, an additional 0.05 t reduces exposure by 2.6 dB. Near the minimum exposure, an additional 0.17 t reduces it by only 0.005 dB. Along the benchmark curve, the marginal reduction decreases from 74 to 0.03 dB per tonne. As expected for a convex fuel rate, none of the 200 feasible perturbations uses less fuel than the constant-speed plan. The lowest consumption among these perturbations is 8.67 t, compared with 8.58 t at constant speed.

Tangent-cone continuation gives 22 interior points in 7 s, each on or below the discretized dynamic-programming front. The differences are approximately 0.01 dB along the interior of the curve and up to 0.54 dB near minimum fuel, where continuous speed changes are smaller than the grid step. The fuel-constrained method matches within 0.006 dB at 20 fuel limits in 8 s without exceeding them.

We next examined the effect of projecting the gradient before each speed update. With the original gradient, three of eight solutions were dominated by up to 3.5 dB despite four starts of 800 steps each. With the projected gradient, none was dominated. With energy-based scalarization, tangent gradients similarly give points within 0.005 dB, whereas raw gradients leave six out of eight dominated by up to 6.0 dB. These comparisons support the conditioning explanation in Sec.~\ref{sec:gradplan}, without establishing global convexity. As a numerical check, releasing bound-active legs according to Eq.~(\ref{eq:tangent}) preserved the dominance counts obtained with fixed active legs and changed the reported gaps by less than or equal to 0.001 dB.

\subsection{Effect of environmental uncertainty on exposure and plan comparisons}
\label{sec:twinuq}
We now examine whether a plan selected under nominal conditions retains its advantage as the environment changes. We first use five forward-mode calculations to obtain exposure sensitivities to two sound-speed empirical orthogonal functions (EOFs)~\cite{leblanc1980underwater}, seabed speed, attenuation and bathymetry scale. August mean profiles from the 2017--2023 climatology at ten SalishSeaCast stations are interpolated onto ten depth knots. Singular value decomposition (SVD) of anomalies about the station mean gives dimensionless modes $\mathbf v_k$ with unit Euclidean norm, explaining 95.7 percent of the variance. We perturb the nominal whale profile as $\mathbf c=\mathbf c_{\mathrm{nom}}+\sum_{k=1}^2 t_k\,\mathrm{sd}_k\mathbf v_k$, with independent $t_k\sim\mathcal N(0,1)$. For singular values $\varsigma_k$, the score spreads $\mathrm{sd}_k=\varsigma_k/\sqrt{10-1}$ are 10.41 and 7.61 m s$^{-1}$, corresponding to prior amplitude variances of 108.4 and 58.0 (m s$^{-1}$)$^2$, or knotwise root-mean-square (RMS) perturbations of 3.29 and 2.41 m s$^{-1}$. EOF signs follow the SVD convention. The assumed prior standard deviations for the seabed speed, attenuation, and bathymetry scale are 50 m s$^{-1}$, 0.2 dB per wavelength and 5 percent.

\begin{figure*}[tbp]
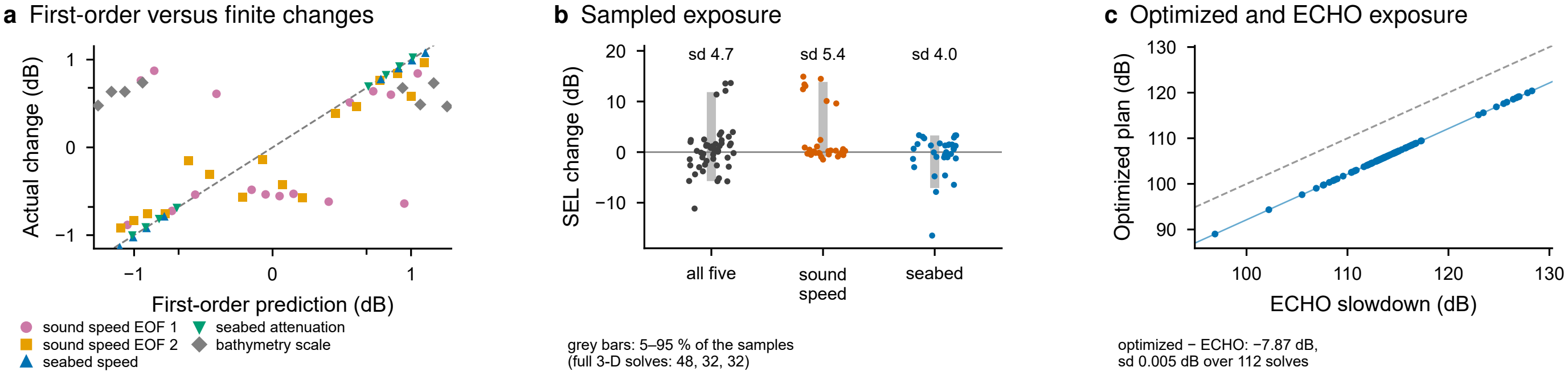

\centering
\pnl{53.5mm}{a}{First-order versus finite changes}{panels/twin_oat.pdf}\hfill
\pnl{53.5mm}{b}{Sampled exposure}{panels/twin_mc.pdf}\hfill
\pnl{53.5mm}{c}{Optimized and ECHO exposure}{panels/twin_robust.pdf}
\caption{Environmental uncertainty. (a) Finite exposure changes versus first order; dashed denotes equality. (b) Full 3-D samples: 48 joint, 32 sound-speed, and 32 seabed draws; gray bars show 5--95 percent ranges. (c) Optimized versus ECHO exposure over all 112 draws; the solid line shows the mean offset.}
\label{fig:uq}
\end{figure*}

The linear approximation holds over a wider range for the seabed properties than for the sound-speed profile or bathymetry. For the seabed properties, perturbations up to one prior standard deviation agree with first order within 26 percent, and seabed speed has correlation 0.82 with sampled exposure (Fig.~\ref{fig:uq}a). A $\pm0.1$-standard-deviation perturbation of sound-speed mode 2 gives $-0.17$ and $+0.19$ dB versus $\mp0.20$ dB predictions. Beyond 0.25 standard deviations the response is nonlinear, while steps of $10^{-3}$--$3\times10^{-2}$ reveal jumps up to 0.07 dB. Bathymetry-scale derivatives predict 0.005 percent depth changes but not 0.05 percent as reflected rays switch facets. Interpolated normals do not resolve this limitation.

For 32 sound-speed profiles, the three-dimensional calculations give a standard deviation of 5.4 dB in exposure, compared with the first-order estimate of 2.5 dB (Fig.~\ref{fig:uq}b). Seven profiles increase exposure by 9.6--14.9 dB and have a sound-speed minimum at 3.5 m, with gradients of $+0.27$--$+1.14$ s$^{-1}$ below it. This near-surface structure changes the propagation between the animal at 1 m depth and the vessel source at 6 m depth; other profiles remain within $-1.5$ -- $+2.4$ dB.

A duct only a few meters thick cannot trap the 100--200 Hz energy near the peak of the ship spectrum as it traps 1 kHz energy, and a receiver at 1 m depth lies within the Lloyd-mirror null of the surface at those frequencies, so the broadband reuse of an incoherent 1 kHz field could overstate this response. We therefore recomputed the nominal and the most strongly ducted profile, which raises exposure by 14.9 dB, with coherent and incoherent three-dimensional fields at 63, 126, 251 and 501 Hz, assigning each band below 708 Hz the field at its nearest solved frequency.

The incoherent fields reproduce the 1 kHz result because the geometric beam intensities in this calculation are independent of frequency in the absence of a beam-width floor. Coherent fields lower the absolute exposure by 7.9 dB for the nominal profile and 6.7 dB for the ducted one, reflecting the surface interference near the animal, while the ducted-minus-nominal change remains 16.0 dB. Within beam theory, the ducting response is thus not an artifact of the broadband reuse, but the absolute exposures of the incoherent analysis are several decibels high at the dominant shipping frequencies. Coherent Gaussian beams are themselves a high-frequency approximation for a duct a few meters thick at 63--250 Hz, so a normal-mode or parabolic-equation reference is still needed to bound the low-frequency response.

Changes in seabed properties also affect exposure. At low seabed speed, the critical grazing angle narrows from $25.7^\circ$ to $10.0^\circ$ at $-2.8$ prior standard deviations, and exposure falls by 16.5 dB, reflecting the change in bottom reflection. These nonlinear responses make the joint first-order estimate of 7.4 dB insufficient on its own. Its per-parameter contributions are 1.5 and 2.1 dB for the two sound-speed modes, 2.1 dB for seabed speed, 1.1 dB for attenuation and 6.6 dB for bathymetry scale, so 78 percent of the first-order variance comes from the bathymetry-scale derivative, which was shown above to fail beyond 0.005 percent depth changes against a 5 percent prior.

The 48 joint draws give a sampled standard deviation of 4.7 dB, against 5.4 dB for the 32 sound-speed draws and 4.0 dB for the 32 seabed draws. The small samples and the few strongly ducted profiles make it difficult to rank these estimates. The bootstrap 95 percent intervals are 3.2--5.9, 3.6--6.4 and 2.1--5.7 dB, respectively. The corresponding 5--95 percent ranges of 109.8--127.4, 114.6--129.4 and 108.4--118.8 dB describe the distributions better than their standard deviations. Table~\ref{tab:unc} separates these samples because they represent different sources of variability. We use the pooled set of 112 scenarios only to compare the fixed plans.
\begin{table}[tbp]\centering
\caption{Exposure variability in C1M1. The upper rows give absolute SEL and bootstrap intervals for its standard deviation. The lower rows give the standard deviation of paired differences across the pooled scenarios. Percentiles refer to SEL in dB re 1 $\mu$Pa$^2$ h.}\label{tab:unc}
\begin{tabular}{lrrrr}\hline
Inputs varied & Draws & SD (dB) & 95\% interval (dB) & 5th--95th percentiles\\\hline
Sound speed &32&5.4&3.6--6.4&114.6--129.4\\
Seabed &32&4.0&2.1--5.7&108.4--118.8\\
All five inputs &48&4.7&3.2--5.9&109.8--127.4\\\hline
\multicolumn{5}{l}{Paired SEL differences relative to the ECHO slowdown}\\
Optimized plan &112&0.005& & \\
Fuel-weighted plans &112 each&0.9, 1.2, 1.4& & \\\hline
\end{tabular}\end{table}

\subsection{Environmental dependence of the benefit of a slowdown}

Although absolute exposure varies by more than 10 dB across the 112 environmental realizations, the difference between the optimized plan and the ECHO slowdown has a mean of $-7.87$ dB and a standard deviation of only 0.005 dB (Fig.~\ref{fig:uq}c). The optimized vessel speed is 8.0 kn and the ECHO speed is 11.5 kn over nearly all of the acoustically contributing region. Equation~(\ref{eq:pairbound}) therefore predicts a difference of $50\log_{10}(8.0/11.5)=-7.88$ dB for a constant speed ratio. The small variation arises from legs crossing the boundary of the acoustic field.

To test plans whose speed varies within the field, we re-evaluated three fuel-weighted DP plans of Sec.~\ref{sec:front}, which use 8--13 kn inside it, over the same 112 regenerated environments; the regeneration reproduces the stored exposures to $10^{-14}$ dB. The signed differences from the ECHO slowdown have standard deviations of 0.9, 1.2 and 1.4 dB and range from $-7.9$ to $-2.2$ dB across environments. When the speed varies near the animal, changes in propagation alter the relative contributions of the slow and fast legs. The difference between plans can then change by several decibels even along the same route. The negative differences indicate that each plan retained a lower SEL than the ECHO slowdown across all tested environmental scenarios.

We also evaluated the plans in 128 independent realizations drawn jointly from the same environmental priors. Relative to the ECHO slowdown, the exposure-optimal and constant-speed plans have standard deviations of 0.018 and 0.014 dB, a plan limited to 13.5 kn has 0.105 dB, the three fuel-weighted plans 1.1--1.6 dB, and slowdowns to 8 kn within 8 and 10 km of the whale 1.76 and 1.25 dB. The first-order standard deviation from Eq.~(\ref{eq:pairvar}) is within a factor of 1.35 of these sampled values for the fuel-weighted plans, the slowdowns and the limited plan (Fig.~\ref{fig:modelenv}a). For the two near-invariant plans it gives 0.06--0.15 dB, mostly through the bathymetry-scale term. Re-optimizing for each of 64 environments returned plans whose exposure differed from the nominal plan's by $10^{-12}$ dB. In these 64 cases, every optimized plan maintained 8 kn over the same part of the route. Updating the environment changed the predicted exposure but had little effect on the preferred speed profile.

\section{Closed-loop voyage planning}
\label{sec:closedres}
\subsection{Representative voyage with five moving whales}
We next consider case C1M2~\cite{venkateshwaran2025mute} to assess the performance of adaptive voyage planning under dynamic encounter conditions. We sample the initial positions of five whales from the August distribution between Haro Strait and Boundary Pass and simulate their motion using the zero-mean OU model. We add synthetic traffic, three whale-watching boats, simulated hydrophones and the simulated source and propagation errors of Sec.~\ref{sec:dss}. Propagation uses an August Nx2D atlas of 88 coherent fields along the corridor with an elastic seabed, computed with the 2-D solver of Sec.~\ref{sec:acoustic}. Two 12.9 h runs share the true animals: the ECHO slowdown as a fixed profile, and the twin's receding-horizon gradient planner of Sec.~\ref{sec:closedloop}. The planner re-optimized 25 times after departure, with a median of 5.5 s per replan; the ECHO and replanning runs take 0.9 and 3.2 min on the laptop CPU.

\begin{figure*}[tbp]
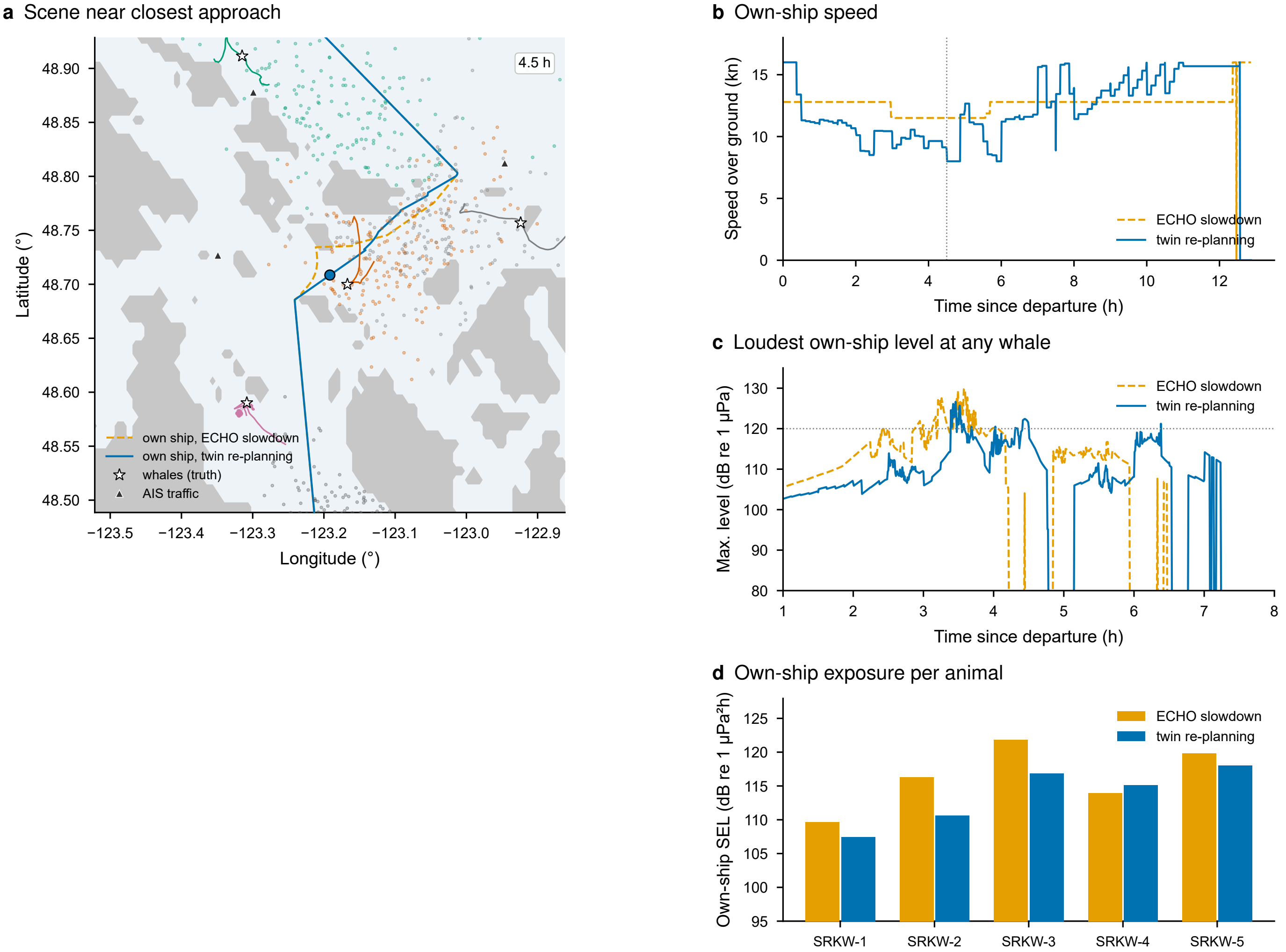

\centering
\pnl{81mm}{a}{Scene near closest approach}{panels/cl_scene.pdf}\hfill
\begin{minipage}[t]{81mm}
\pnl{81mm}{b}{Own-ship speed}{panels/cl_speed.pdf}\\[1.5mm]
\pnl{81mm}{c}{Loudest own-ship level at any whale}{panels/cl_spl.pdf}\\[1.5mm]
\pnl{81mm}{d}{Own-ship exposure per animal}{panels/cl_sel.pdf}
\end{minipage}
\caption{Closed-loop voyage of case C1M2 with traffic, whale-watching boats, simulated hydrophones and simulated source and propagation errors; ECHO slowdown (dashed) and receding-horizon replanning (solid) with identical true animals. (a) Own-ship tracks, the replanning ship at 4.5 h (blue dot), true animal positions (stars) with their tracks over $\pm1$ h, pod belief particles (colored dots) and active AIS traffic (triangles); land is gray. (b) Speed over ground; the dotted line marks the time of (a). (c) Maximum over the five animals of the own-ship received level; the dotted line is the 120 dB broadband behavioral reference. Gaps occur when no animal receives energy from the ship. (d) Own-ship SEL per animal.}
\label{fig:closed}
\end{figure*}

Figure~\ref{fig:closed}a shows the vessel and whale positions 4.5 h after departure, about an hour after the peak received level. The digital twin represents the estimated spatial distribution of each pod through its particle ensemble, while 13 simulated AIS vessels are active nearby. Adaptive replanning reduces vessel speed to 8--11 kn during the approach to the whales and subsequently compensates for the additional transit time by increasing speed to up to 16 kn (Fig.~\ref{fig:closed}b). The loudest own-ship level at any whale peaks at 126.7 dB re 1 $\mu$Pa, against 129.8 dB under the ECHO slowdown, and exceeds 120 dB for 19 min instead of 42 min (Fig.~\ref{fig:closed}c). The mean own-ship exposure across the five animals falls from 116.3 to 113.6 dB re 1 $\mu$Pa$^2$ h, by 2.7 dB. Per animal, the changes are $-2.2$, $-5.7$, $-5.0$, $+1.2$ and $-1.8$ dB (Fig.~\ref{fig:closed}d). The planner minimizes the mean over the forecast animals, so it can accept more exposure for one animal.

The five whales occupy different parts of the route. Slowing down near one whale may therefore have little effect on another. In addition, the spread in predicted positions reaches several kilometers after 60 min (Fig.~\ref{fig:animals}f). Traffic further restricts the time available for a slowdown. Under the ECHO plan, the vessel made seven collision-avoidance maneuvers, including a stop as the stand-on vessel. At the end of the simulation, at least 29 min after the scheduled arrival, it still had 0.18 nautical miles to travel. With replanning, the vessel made three maneuvers and arrived 12 min late. Fuel consumption was 9.06 t with replanning and 9.08 t under the ECHO plan.

\subsection{Exposure and fuel consumption across 25 simulated voyages}
\label{sec:clstudy}
\begin{figure*}[tbp]
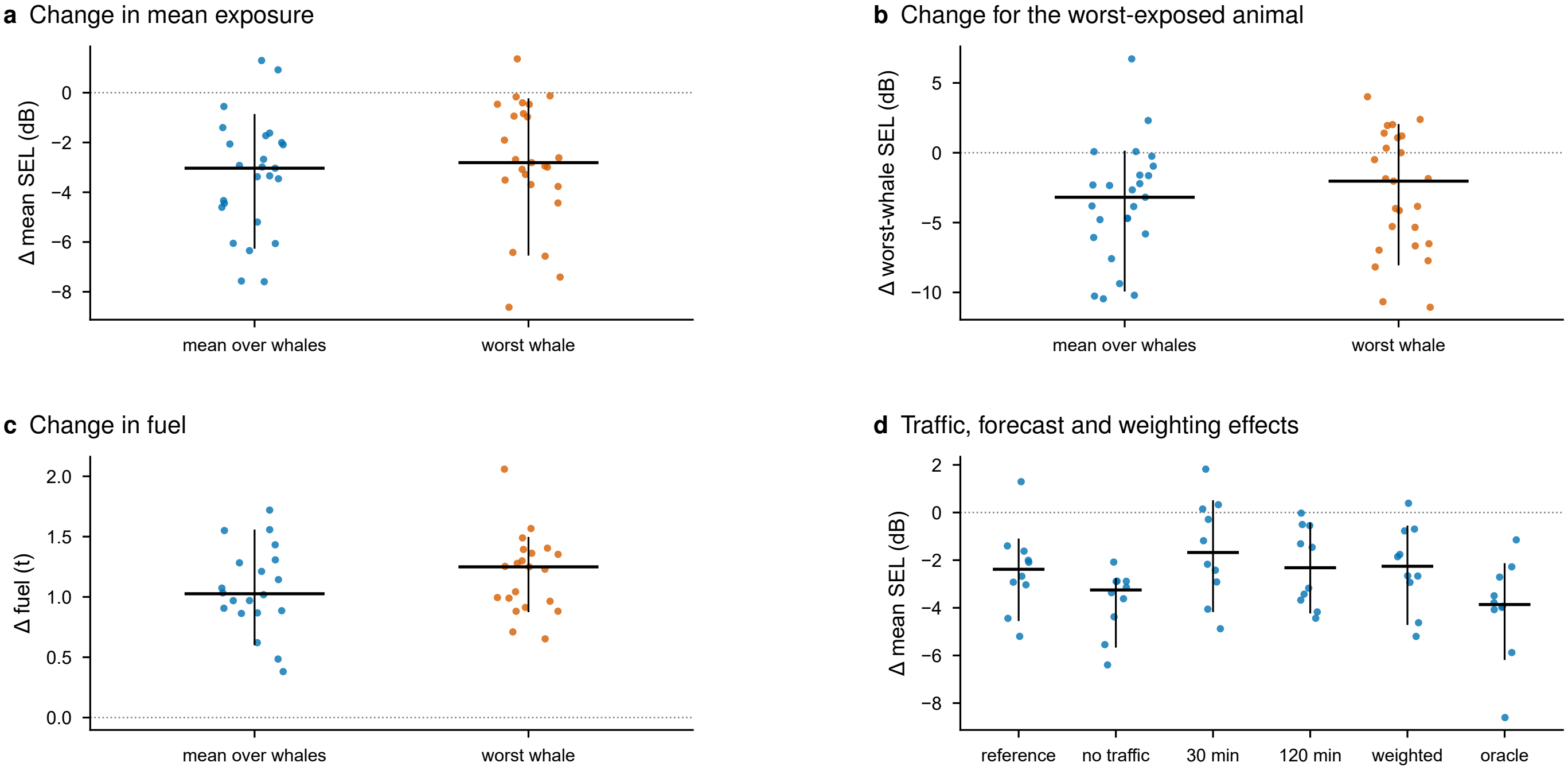

\centering
\pnl{81mm}{a}{Change in mean exposure}{panels/cls_mean.pdf}\hfill
\pnl{81mm}{b}{Change for the worst-exposed animal}{panels/cls_worst.pdf}\\[2mm]
\pnl{81mm}{c}{Change in fuel}{panels/cls_fuel.pdf}\hfill
\pnl{81mm}{d}{Traffic, forecast and weighting effects}{panels/cls_side.pdf}
\caption{Differences between replanning and the ECHO slowdown for the same whale tracks and traffic (C1M2). Points represent voyages. Bars indicate the median and the 10th and 90th percentiles. (a), (b) Mean and maximum individual SEL due to the vessel for both objectives over 25 voyages. (c) Fuel consumption for the 20 paired completions. (d) Mean SEL for the first ten voyages with changes in traffic, forecast horizon, auditory weighting and access to the complete whale tracks. All panels report unweighted exposure where applicable.}
\label{fig:clstudy}
\end{figure*}

To examine how the result depends on the whale positions and traffic, we simulated 25 voyages with independent realizations of both (Fig.~\ref{fig:clstudy}). For each voyage, all plans used the same whale tracks and traffic. The first realization corresponds to Fig.~\ref{fig:closed}. Replanning to minimize mean exposure reduced the mean SEL due to the vessel in 23 of the 25 voyages relative to the ECHO slowdown. The average reduction was $3.3\pm2.3$ dB (mean and standard deviation). The differences (replanning minus ECHO) ranged from $-7.6$ to $+1.3$ dB, with 10th and 90th percentiles of $-6.2$ and $-0.9$ dB. Table~\ref{tab:paired} summarizes the paired comparisons. We use the voyage as the sampling unit because the five whales share the same vessel trajectory.
\begin{table}[tbp]\centering
\caption{Paired voyage comparisons in C1M2. Positive reductions indicate lower exposure with replanning. Values following $\pm$ are sample standard deviations.}\label{tab:paired}
\begin{tabular}{lr}\hline
Measure & Result\\\hline
Lower mean exposure with replanning &23 of 25 voyages\\
Mean reduction, all pairs &$3.3\pm2.3$ dB\\
Completed voyages, ECHO and replanning &22 and 23 of 25\\
Mean reduction, 20 completed pairs &$3.4\pm2.6$ dB\\
Additional fuel, 20 completed pairs &$1.1\pm0.4$ t\\
Median reduction in highest individual SEL &3.2 dB\\
Increased individual SEL &16\% of 122 encounters\\
Largest individual increase &9.0 dB\\\hline
\end{tabular}\end{table}

The highest individual exposure decreased by a median of 3.2 dB. The whale receiving the highest exposure could differ between plans. When we compared the two plans for each of the 122 whales encountered, 16 percent received more noise under replanning, with increases of up to 9.0 dB. This percentage refers to the 122 reported encounters out of 125 simulated whale instances.

At the end of the 12.9 h simulation, the vessel had yet to complete three voyages under the ECHO slowdown and two different voyages under replanning. The remaining distances were 0.08, 0.18 and 15.3 nautical miles for the slowdown and 0.14 and 5.4 nautical miles for replanning. For the 20 voyages completed under both plans, the reduction remained similar at $3.4\pm2.6$ dB. The vessel used $1.1\pm0.4$ t more fuel with replanning. Assuming independent voyage draws, approximate 95 percent Student $t$ intervals for the mean reductions are 2.35--4.25 dB for all voyages and 2.18--4.62 dB for the completed pairs. The corresponding interval for additional fuel is 0.91--1.29 t. These intervals use the rounded means and standard deviations and describe variability within the simulation.

To estimate the contribution of traffic delays to fuel consumption, we repeated the first ten voyages without traffic. For these voyages, the additional fuel consumption was 1.1 t with traffic and $0.9\pm0.2$ t without traffic. All voyages without traffic were completed. Thus, about 80 percent of the additional fuel consumption persisted in the absence of traffic. The median delay on completed voyages was 12 min for both plans. Over all 25 voyages, the vessel made an average of 6.4 collision-avoidance maneuvers under the ECHO slowdown and 6.8 with replanning.

\subsection{Individual exposure and the effect of forecast uncertainty}
Since a reduction in the mean can coincide with an increase for an individual whale, we repeated the simulations using the smooth maximum defined in Sec.~\ref{sec:closedloop}. Compared with minimizing the mean, this objective reduced the highest individual exposure in only 12 of 25 voyages. On average, the highest exposure increased by $0.7\pm3.3$ dB (median $+0.5$ dB) and the mean exposure increased by 0.5 dB.

The planner estimates which whale will receive the highest exposure from its forecast position. Beyond 60 min, it assumes that each whale remains at the last predicted position. To examine the combined effect of forecast error and this assumption, we supplied the actual simulated tracks for the remainder of the first ten voyages. With these tracks, minimizing the mean reduced exposure relative to the ECHO slowdown by $4.0\pm2.1$ dB, compared with $2.4\pm1.8$ dB using the forecasts. The reduction improved in seven of ten voyages, with an average gain of 1.6 dB.

With the complete tracks, minimizing the smooth maximum reduced the highest individual exposure relative to minimizing the mean in seven of ten voyages, compared with four of the same ten using forecasts. The median reduction with complete tracks was 0.7 dB (mean $0.6\pm2.3$ dB), at the expense of a 1.3 dB increase in mean exposure. These comparisons suggest that forecast errors and the finite horizon limit the benefit of minimizing the highest exposure. The ten voyages provide only a preliminary estimate of this effect.

\subsection{Traffic, forecast duration and auditory weighting}
We also varied traffic, forecast duration and auditory weighting separately for the first ten voyages (Fig.~\ref{fig:clstudy}d). Without traffic and whale-watching boats, the reduction grows from $2.4\pm1.8$ to $3.7\pm1.3$ dB, consistent with collision-avoidance maneuvers consuming time slack that replanning would otherwise spend near the animals. A 30 min forecast horizon gives $1.6\pm2.1$ dB, while 60 and 120 min give $2.4\pm1.8$ and $2.3\pm1.7$ dB, indicating little additional benefit from extending the forecast beyond 60 min in these voyages.

Planning on exposure weighted for the killer-whale hearing group~\cite{southall2019marine} lowers the own-ship weighted SEL relative to the ECHO slowdown by $2.2\pm2.0$ dB, but the difference in weighted SEL between the two planning objectives is only $0.1\pm1.3$ dB on the same draws. Because JOMOPANS-ECHO changes all bands by the same $60\log_{10}(v/v_{\mathrm{ref}})$, auditory weighting changes the relative contributions of different locations along the route. In these voyages, this change had little effect on the optimized exposure. The variation among voyages is comparable to the differences between these settings.

\subsection{Controlled comparison of voyage policies}
\label{sec:policies}
\begin{figure*}[tbp]
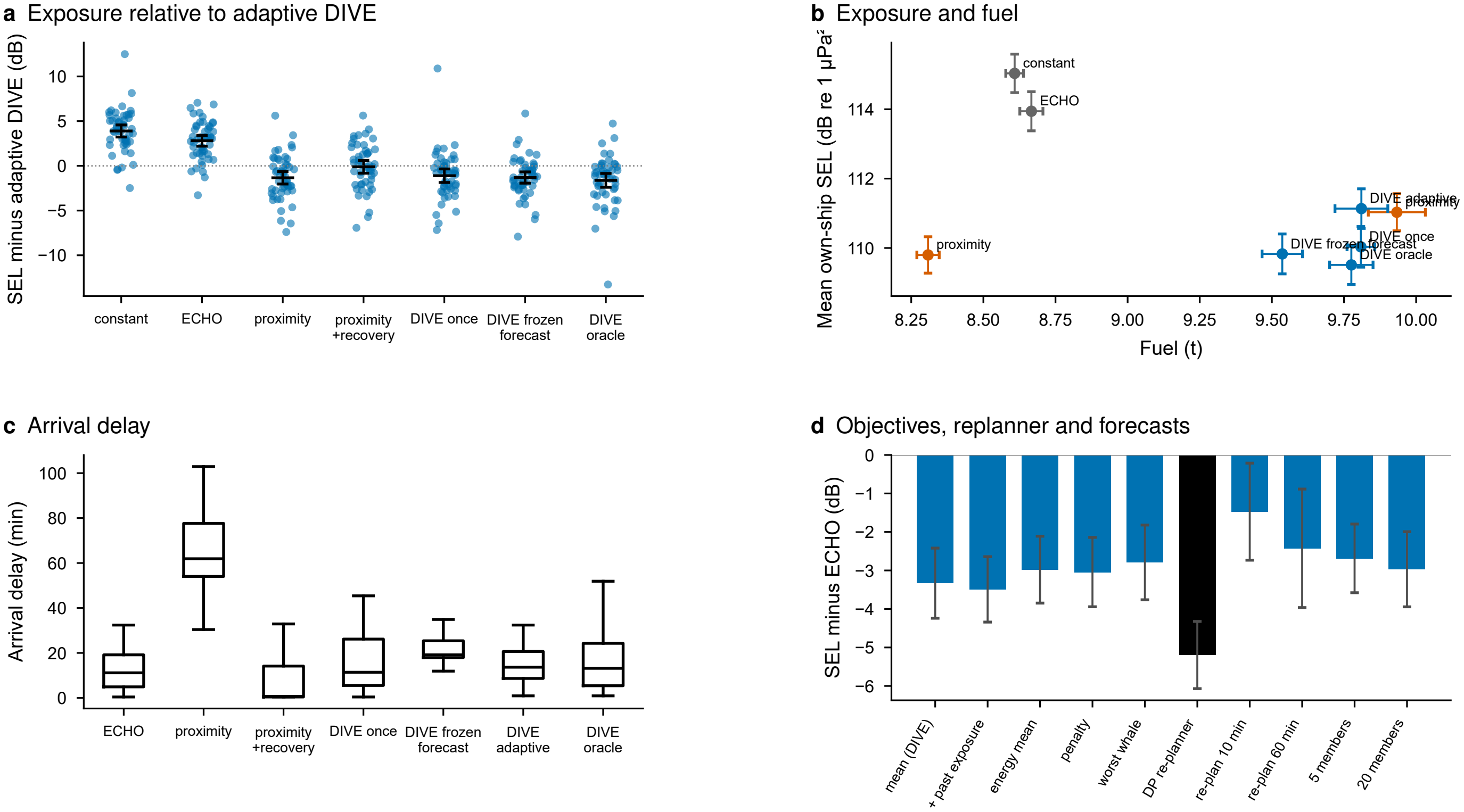

\centering
\pnl{81mm}{a}{Exposure relative to adaptive DIVE}{panels/rv_pol_paired.pdf}\hfill
\pnl{81mm}{b}{Exposure and fuel}{panels/rv_pol_fuel.pdf}\\[2mm]
\pnl{81mm}{c}{Arrival delay}{panels/rv_pol_delay.pdf}\hfill
\pnl{81mm}{d}{Objectives, replanner and forecasts}{panels/rv_pol_variants.pdf}
\caption{Controlled policy comparison in C1M2. (a) Paired difference in mean own-ship SEL from adaptive DIVE (P6) over 50 voyages; points are voyages, bars the mean and 95 percent interval. (b) Mean SEL against mean fuel with standard errors. (c) Arrival delay. (d) Mean paired difference from the ECHO slowdown for the objectives and the dynamic-programming replanner (25 voyages) and for the replanning interval and forecast members (10 voyages), with 95 percent intervals.}
\label{fig:policies}
\end{figure*}

The comparison with the ECHO slowdown alone does not separate the contributions of acoustic prediction, optimization and forecast updates. We therefore compared eight policies on 50 new voyages, with independent whales and traffic, each run until arrival: P0, constant speed; P1, the ECHO slowdown; P2, a slowdown to 8 kn while the nearest tracked pod is within a radius $R$ of the ship, at the departure cruise speed elsewhere; P3, the same slowdown with the speed elsewhere recomputed at every step to cover the remaining distance in the remaining time; P4, DIVE optimized once at departure; P5, DIVE replanned every 30 min on the forecast made at departure; P6, DIVE replanned every 30 min on new 60 min forecasts, as in Sec.~\ref{sec:clstudy}; and P7, P6 with the true future tracks. The radius $R=10$ km was selected from 2, 5 and 10 km on ten separate calibration voyages and lies at the edge of that range. Table~\ref{tab:policies} and Fig.~\ref{fig:policies} give the paired results with bootstrap 95 percent intervals.

\begin{table}[tbp]\centering
\caption{Policy comparison on 50 voyages of C1M2. SEL is the mean own-ship exposure of the five whales in dB re 1 $\mu$Pa$^2$ h; differences are paired with P6 and include 95 percent bootstrap confidence intervals. Fuel consumption is the mean and arrival delay is the median.}\label{tab:policies}
\begin{tabular}{lrrrr}\hline
Policy & SEL & SEL $-$ P6 (dB) & Fuel (t) & Delay (min)\\\hline
P0 Constant speed &115.03&$+3.90$ [3.23, 4.59]&8.61&11.4\\
P1 ECHO slowdown &113.94&$+2.81$ [2.20, 3.41]&8.67&11.2\\
P2 Distance slowdown &109.80&$-1.34$ [$-2.02$, $-0.63$]&8.31&61.9\\
P3 P2, schedule recovery &111.03&$-0.11$ [$-0.82$, 0.62]&9.93&0.7\\
P4 DIVE, once at departure &110.03&$-1.10$ [$-1.80$, $-0.32$]&9.81&11.4\\
P5 DIVE, departure forecast &109.83&$-1.31$ [$-1.95$, $-0.70$]&9.54&19.2\\
P6 DIVE, adaptive &111.14&0&9.81&13.7\\
P7 DIVE, true tracks &109.51&$-1.62$ [$-2.44$, $-0.87$]&9.78&13.2\\\hline
\end{tabular}\end{table}

Adaptive DIVE (P6) reduced the mean SEL by 2.8 dB relative to the ECHO slowdown, with lower exposure in 90 percent of the voyages, and by 3.9 dB relative to constant speed, for 1.1--1.2 t of additional fuel. Nineteen percent of the whales received more noise than under the ECHO slowdown, compared with 16 percent in Sec.~\ref{sec:clstudy}. The controlled policies, however, do not show a benefit from updating the forecasts. Optimizing once at departure (P4) gave 1.1 dB lower exposure than P6 for the same mean fuel consumption, and replanning on the departure forecast (P5) 1.3 dB lower; the two did not differ significantly from each other (0.2 dB, interval $-0.3$ to 0.7 dB). The distance-based slowdown with schedule recovery (P3) gave a mean SEL 0.11 dB below P6 (interval $-0.8$ to 0.6 dB), arrived a median 0.7 min late instead of 14 min, and used 0.1 t more fuel. Without schedule recovery (P2) the ship was 1.3 dB quieter than P6 and used 1.5 t less fuel, but arrived a median 62 min late, at the expense of schedule adherence. The true future tracks (P7) lowered exposure by a further 1.6 dB.

We varied the replanning interval and the number of forecast realizations for the first ten voyages of Sec.~\ref{sec:clstudy}. Relative to replanning every 30 min, replanning every 10 or 15 min raised the mean SEL by 0.9 and 1.1 dB, and every 60 min left it unchanged ($-0.01$ dB). Averaging the objective over 5 or 20 forecast members per pod instead of one draw lowered it by 0.3 and 0.6 dB and reduced the spread of the paired difference from the ECHO slowdown from 1.8 to 1.4--1.6 dB. A 15 min horizon lowered it by 0.2 dB.

Among the objectives, evaluated on the 25 voyages of Sec.~\ref{sec:clstudy}, adding each whale's past exposure gave the largest reduction relative to the ECHO slowdown, 3.5 dB against 3.3 dB for $\mathcal J_{\mathrm{mean}}$ (Fig.~\ref{fig:policies}d). The energy mean, the penalty for predicted exposure above the ECHO reference and the smooth maximum gave 2.8--3.0 dB, and did not lower the fraction of whales receiving more noise (19--25 percent against 16 percent). Replacing the gradient replanner by dynamic programming, at a median of 3.1 s per replan, lowered the mean SEL by a further $1.9\pm1.4$ dB, to 5.2 dB below the ECHO slowdown, reduced the fraction of whales receiving more noise to 11 percent, and used 0.3 t more fuel. On the coherent atlas of these voyages, the gradient replanner leaves part of the attainable reduction (Fig.~\ref{fig:scaling}d).

To test the sensitivity to the movement model, we repeated the first ten voyages of Sec.~\ref{sec:clstudy} with the true whales moving under the habitat model of Eqs.~(\ref{eq:movement})--(\ref{eq:drive}) instead of the zero-mean OU model. Forecasting with the zero-mean OU model or with the habitat model then gave a reduction of 3.0 dB relative to the ECHO slowdown in both cases, to the reported precision. Averaging the objective over 20 habitat-model forecast members raised the reduction to 4.0 dB, a further $1.0\pm1.1$ dB, within 0.3 dB of a planner given the true tracks (4.3 dB). It was also the only forecast that substantially lowered the exposure of the most exposed whale, by 4.6 dB against 1.2--1.7 dB for single draws and 3.8 dB with the true tracks.

\section{Discussion}\label{sec:discussion}
\subsection{Acoustic model fidelity and the interpretation of exposure}
\label{sec:dashboard}
\begin{figure*}[tbp]
\centering
\pnl{53.5mm}{a}{Ship source spectrum}{panels/model_source.pdf}\hfill
\pnl{53.5mm}{b}{Hearing thresholds}{panels/model_hearing.pdf}\hfill
\pnl{53.5mm}{c}{Fuel rate and brake power}{panels/model_fuel.pdf}\\[2mm]
\begin{minipage}[t]{107mm}\raggedright{\sffamily\fontsize{8}{9.6}\selectfont\textbf{d}\enspace Operational view}\\[0.6mm]
\includegraphics[width=107mm]{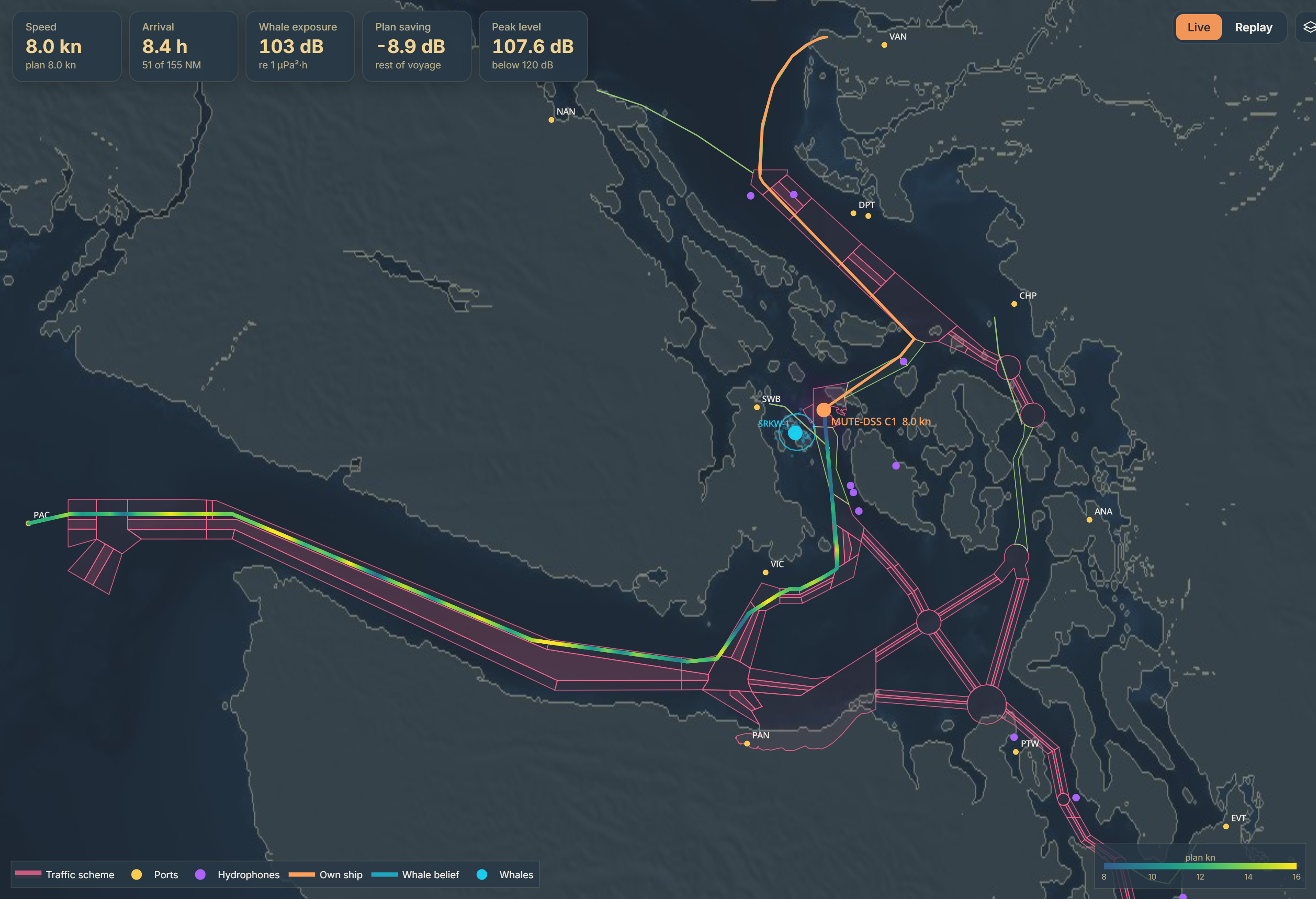}\end{minipage}\hfill
\begin{minipage}[t]{53.5mm}\raggedright{\sffamily\fontsize{8}{9.6}\selectfont\textbf{e}\enspace Received spectrum at the whale}\\[0.6mm]
\includegraphics[width=53.5mm]{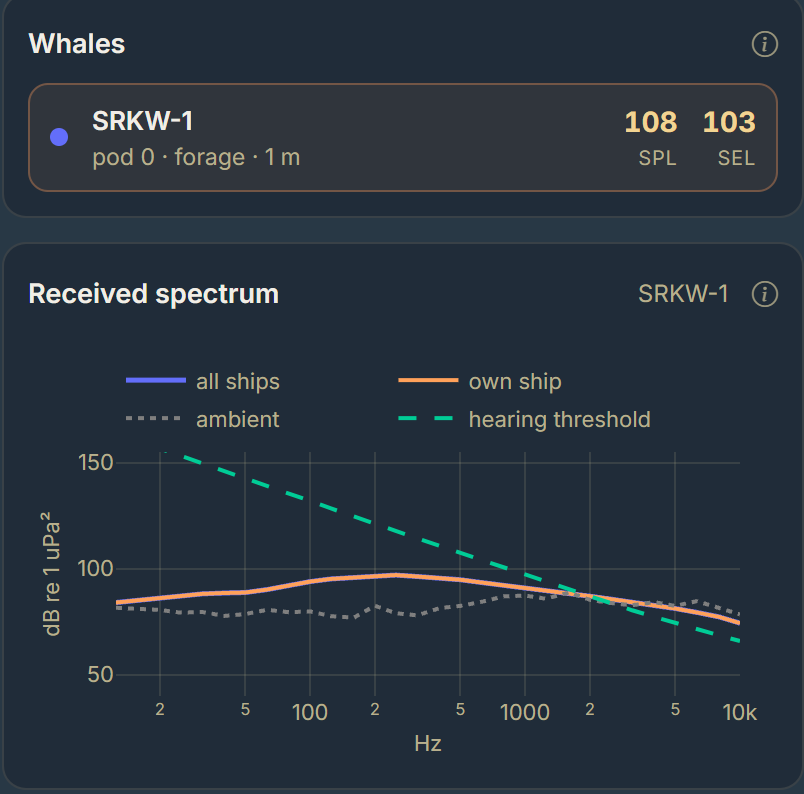}\\[1.5mm]
{\sffamily\fontsize{8}{9.6}\selectfont\textbf{f}\enspace Predicted exposure}\\[0.6mm]
\includegraphics[width=53.5mm]{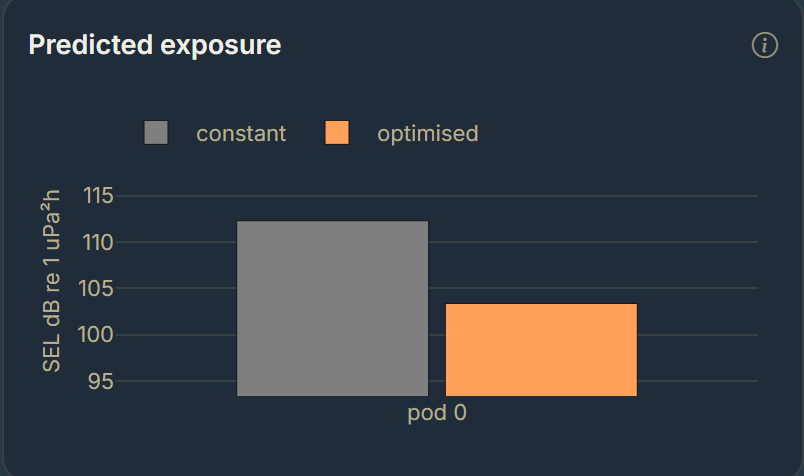}\end{minipage}
\caption{Component models and interface. (a) Vessel source spectrum at five speeds. (b) Implemented composite audiograms with Southall group labels; the dotted 120 dB line is a broadband behavioral reference, not a frequency-specific hearing or injury threshold. (c) Fuel rate and power. (d)-(f) Operational view, received spectrum, and remaining exposure.}
\label{fig:models}
\end{figure*}

The source and fuel models illustrate the competing physical mechanisms underlying the exposure--fuel trade-off (Fig.~\ref{fig:models}a--c). The source spectrum peaks near 100--200 Hz, and broadband level rises from 179.9 to 198.0 dB re 1 $\mu$Pa m between 8 and 16 kn, consistent with Eq.~(\ref{eq:SL}). The fuel rate increases from 0.18 to 1.39 t h$^{-1}$. These strongly nonlinear dependencies explain why spatial redistribution of vessel speed can substantially reduce acoustic exposure at the expense of additional fuel consumption. The implemented hearing-group audiograms give the killer-whale curve a 103.9 dB threshold at 630 Hz; these illustrative detection thresholds are distinct from auditory weighting and injury criteria.

The display shows the vessel speed, received spectrum and noise footprint 15 min before closest approach in C1M1. At 8 kn, the predicted exposure over the remaining voyage is about 103 dB, compared with 112 dB at constant speed (Fig.~\ref{fig:models}d--f). At that time the whale is 6.78 km from the ship. With the same fluid seabed, incoherent 630 Hz fields give 71.2 dB TL in full 3-D and 119.4 dB in Nx2D at the whale's range and 2 m depth, a 48.2 dB difference consistent with cross-bearing paths around a shallow bank that the radial Nx2D calculation cannot represent. The stationary-animal planning and uncertainty results use the full three-dimensional field, whereas the closed-loop voyages of Secs.~\ref{sec:closedres} and~\ref{sec:clstudy} use the Nx2D atlas, which misses such cross-bearing paths.

To determine whether similar differences occur along the C1M2 corridor, we repeated the comparison at the closest approach of the ship to each animal in the voyage of Fig.~\ref{fig:closed} and four further closed-loop voyages, with fresh Nx2D and full 3-D slices along the exact bearing, both incoherent at 126 and 631 Hz over a fluid seabed. The atlas itself is coherent, uses an elastic seabed and interpolates between 24 bearings, so this compares the propagation physics rather than the atlas.

The three-dimensional model predicts a propagation path in 22 of the 23 encounters. In two of these encounters, Nx2D predicts no path, while the three-dimensional model gives a TL of 73 dB at 126 Hz. In the other 20 encounters, Nx2D predicts a higher TL than the three-dimensional model by a median of 2.5 dB at 126 Hz and 3.2 dB at 631 Hz, by more than 10 dB in 3 encounters and by up to 24 dB, and lower in at most 2. Nx2D propagation with the same physics therefore tends to underestimate the received level at the animals by a few decibels, and occasionally misses the dominant path.

In the closed-loop study, both the planner and the simulated truth use this atlas, and the hidden 3 dB TL mismatch of Sec.~\ref{sec:dss} is a smooth random field rather than this structural error. The closed-loop results therefore do not test how an Nx2D planner performs against three-dimensional propagation. The comparison suggests that Nx2D may underestimate exposure and alter the difference between plans where cross-bearing paths dominate.

\begin{figure*}[tbp]
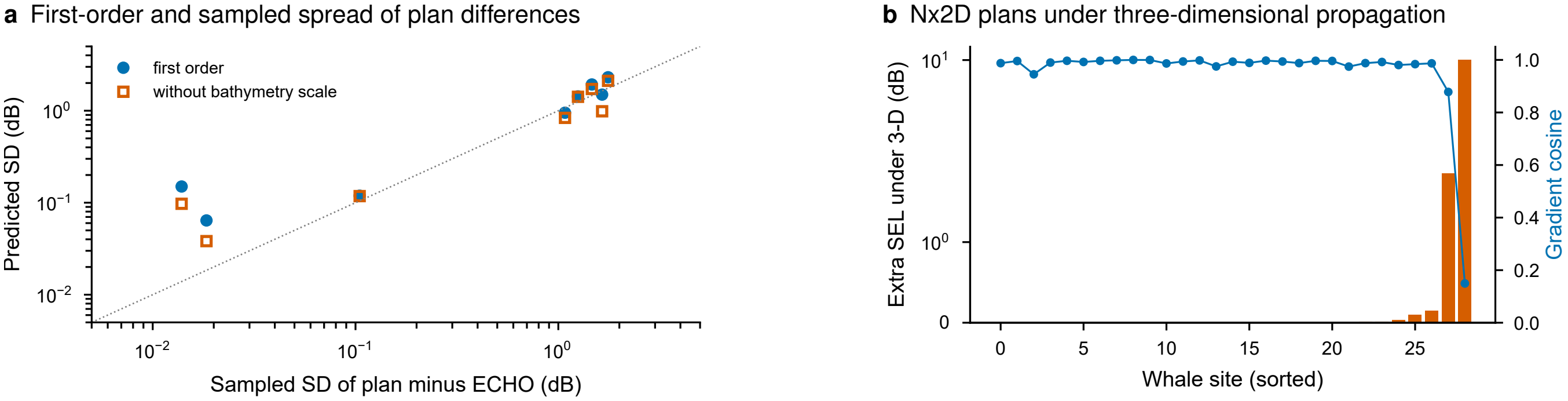

\centering
\pnl{81mm}{a}{First-order and sampled spread of plan differences}{panels/rv_env_pred.pdf}\hfill
\pnl{81mm}{b}{Nx2D plans under three-dimensional propagation}{panels/rv_transfer.pdf}
\caption{Environment and propagation model as decision inputs. (a) Standard deviation of each plan's SEL minus the ECHO slowdown over 128 joint environments against the first-order estimate from the DART sensitivities, with and without the bathymetry-scale term; dotted, equality. (b) Additional three-dimensional exposure from following the plan optimized on Nx2D, at 29 whale positions sorted by size (bars, symmetric-log scale), and the cosine similarity of the two speed gradients (line).}
\label{fig:modelenv}
\end{figure*}

To test whether this structural error changes the recommended plan, we computed matched full three-dimensional and Nx2D reciprocal fields with the same physics (incoherent, 1 kHz, 101 beams, fluid seabed) at the 23 encounter positions and at six further positions drawn from the August density within 8 km of the route. For each position we optimized a plan with each field and evaluated both with the three-dimensional field (Fig.~\ref{fig:modelenv}b). At 27 of the 29 positions, following the Nx2D plan raised the exposure evaluated in three dimensions by at most 0.15 dB (median 0.0005 dB), and the speed gradients of the two models had cosine similarities of 0.95--1.00: both models placed the slowdown where the whale receives most of the acoustic energy, even where their absolute TL differed by several decibels. At the two other positions the decision changed. At one, Nx2D predicted no path to the whale and its plan reverted to constant speed, losing the whole 10.0 dB reduction; at the other, Nx2D was 4.8 dB too loud along the route and placed the slowdown differently, losing 1.85 dB. For a stationary whale, the propagation approximation therefore changes the decision mainly where it removes or relocates the dominant path. This test does not include the coherent elastic atlas or moving whales.

\subsection{Environmental sensitivity and operational constraints}
The spatial distribution of acoustic energy explains two findings in C1M1. First, the whale receives 99.6 percent of the constant-speed exposure energy within 10 km. The vessel can therefore slow down throughout the region that contributes most of the exposure and still meet its arrival time. On routes that remain close to an animal for longer, the time available for a slowdown may limit the reduction attainable under Eq.~(\ref{eq:timebudget}). Second, the optimized and ECHO plans maintain a nearly constant speed ratio over this region. Changes in propagation then affect both plans similarly. When the speed ratio varies along the route, the benefit of a slowdown depends more strongly on where the acoustic energy is concentrated.

The local sensitivities also differ in their range of applicability. Using the rounded contributions in Sec.~\ref{sec:twinuq}, the root sum of squares of the four contributions other than bathymetry is about 3.5 dB. This diagnostic illustrates the influence of bathymetry on the 7.4 dB linear estimate. Omitting that contribution would also omit physical variability in depth. We therefore use the sampled responses to assess finite environmental changes.

In C1M2, a lower mean exposure can coincide with higher exposure for individual whales. Traffic also affects the time available for a slowdown. A vessel that recovers time after a collision-avoidance maneuver may consume more fuel or pass a second whale at a higher speed. The policy comparisons therefore need to be interpreted alongside the arrival delays, fuel consumption and individual exposures in Sec.~\ref{sec:closedres}.

A new forecast can also change where the vessel slows down. With a single realization at each update, the planner may abandon a slowdown selected at the previous update. Averaging over several forecast realizations improved the mean reduction in the ten habitat-model voyages. Whether this approach consistently improves on a plan optimized at departure remains an open question.

\subsection{Assessment with independent observations}
We evaluated DIVE in simulations of one shipping corridor. The gradient checks and comparisons with other planners establish numerical performance under the prescribed conditions. Independent measurements are still needed to assess the accuracy of the predicted exposure. A first step would be to compare predicted and measured band levels during identified vessel transits at Orcasound or Ocean Networks Canada hydrophones. Measurements at several ranges, together with calibrated source levels~\cite{macgillivray2019slowing}, would help distinguish source-level errors from propagation errors. The source-bias estimator in Sec.~\ref{sec:sensors} and the environmental inversion in~\cite{diffjax_methods2026} address these two sources of error. Evaluating the mitigation achieved during vessel operations would also require observations under comparable speed plans.

\section{Conclusions}\label{sec:6}
We developed DIVE to minimize integrated voyage exposure by adapting vessel speed along a fixed route. The digital twin accounts for the effect of each speed change on the source level, the time spent near an animal and the positions of subsequent voyage legs. Analytical integration of the interpolated acoustic field avoids the overestimation of exposure reduction observed with midpoint sampling.

For a stationary whale in Boundary Pass, slowing to 8 kn near the whale and recovering time farther away reduced exposure by 10.027 dB relative to constant speed. The optimized plan reached the analytical bound for the assumed source law. Environmental variability had little effect on the benefit of this plan relative to the ECHO slowdown. The benefit was more sensitive to propagation conditions when vessel speed varied near the whale.

For moving whales, the choice of optimizer and the treatment of forecast uncertainty affected the outcome. In 50 simulated voyages, adaptive DIVE reduced mean exposure by 2.8 dB relative to the ECHO slowdown. However, a plan optimized once at departure gave lower mean exposure than a plan updated every 30 min using a single forecast realization. The simulations also showed that reducing mean exposure did not benefit every whale. Assessing a speed plan therefore requires considering individual exposure, fuel consumption and arrival time alongside the mean reduction.

\appendices
\section{Animal movement and observation models}\label{app:animals}
\subsection{Habitat model}\label{sec:habitat}
We estimate the monthly distribution of Southern Resident killer whales (SRKW) on the bathymetry grid using kernel density estimation. OBIS provides 4810 \emph{Orcinus orca} records in the region; daily deduplication within 1 km leaves 3981 records, and subsequent spatial and temporal thinning~\cite{aiello2015spthin}, one record per dataset, 3 km cell and calendar month, leaves 3049. Most records do not identify the ecotype. Each record of unknown ecotype is weighted by the local SRKW share among identified records within 10 km, with a seasonal kernel and shrinkage toward the regional share. Without the thinning and weighting, sighting-network reports along a ferry route produced a year-round density peak in Active Pass that identified records do not support. Of the 3049 retained records, 2265 lie on the model grid with a nonzero SRKW weight. With record weights $w_r$, positions $\mathbf x_r$ and months $m_r$, the density for month $m$ is
\begin{equation}
\label{eq:habitat}
\begin{gathered}
p_m(\mathbf x)=(1-\lambda_m)\,\hat p_m(\mathbf x)+\lambda_m\,p^{\mathrm{prior}}_m(\mathbf x),\qquad
\hat p_m(\mathbf x)\propto\sum_r w_r\,\omega(m-m_r)\,K_h(\mathbf x-\mathbf x_r),\\
\omega(\Delta)=e^{\kappa[\cos(2\pi\Delta/12)-1]},\qquad
\lambda_m=\frac{n_0}{n_0+\sum_r w_r\,\omega(m-m_r)},
\end{gathered}
\end{equation}
where both terms in Eq.~(\ref{eq:habitat}) are normalized over water deeper than 10 m. Here $K_h$ is a Gaussian kernel with a 4 km bandwidth, $\kappa=2$, $n_0=50$, and $p^{\mathrm{prior}}_m$ is a seasonal mixture of Gaussian hotspots from the literature. The prior weight $\lambda_m$ is 0.43 in February and 0.18 in August. The August density concentrates in Haro Strait, Boundary Pass and west of San Juan Island; in February it spreads west along the Strait of Juan de Fuca toward Swiftsure Bank, but still peaks near Active Pass, where few winter records constrain it (Fig.~\ref{fig:animals}a--c). Thinning reduces the influence of repeated sightings. The winter estimates remain uncertain because the model does not account explicitly for observer effort. The density initializes the animals and drives the habitat term of the movement model.

\subsection{Behavior and diving}
\label{sec:diving}
Each animal follows a semi-Markov behavioral process with four states: travel, forage, rest and social states, with exponential bouts of mean 50, 35, 40 and 25 min. At the end of a bout in state $j$ the next state is $k\ne j$ with probability $P_{jk}=r_k/(1-r_j)$, where $\sum_kr_k=1$. The stationary distribution of this embedded chain is proportional to $r_k(1-r_k)$, so the long-run fraction of time in state $k$ is proportional to $r_k(1-r_k)\tau_k$. Solving $r_k(1-r_k)\propto\pi_k/\tau_k$ therefore makes the time budget equal the configured $\pi=(0.45,0.35,0.12,0.08)$ for mean bout lengths $\tau_k$.

Each dive consists of a descent, a period at depth, an ascent and a surface interval. We prescribe a vertical speed of 1.5 m s$^{-1}$ during descent and ascent. Maximum dive depth is drawn from a state-specific lognormal mixture; deep components are up-weighted by 1.3 in daylight and for males and by 0.5 at night~\cite{baird2005factors}, and each dive is capped 2 m above the local seafloor. Simulating 200 animals for 24 h gives a time budget of 0.442, 0.354, 0.121 and 0.083, a median depth of 2.8 m, a 90th percentile of 68 m, and 24 percent of time below 30 m (Fig.~\ref{fig:animals}e). For comparison, Wright et al.~\cite{wright2017finescale} reported non-foraging dives no deeper than 21 m, a median respiration-dive depth of 2.8 m and a median maximum foraging depth of 34 m for Northern Residents. Using these observations to inform the SRKW model assumes comparable diving behavior between the two populations. The instantaneous depth of each animal is used to evaluate its received acoustic level at every time step.

\subsection{Movement and forecasts}
\label{sec:movement}
Horizontal movement is an Ornstein--Uhlenbeck (OU) velocity process~\cite{johnson2008continuous}. In local east--north coordinates, an animal in behavioral state $k$ obeys
\begin{equation}
\label{eq:movement}
d\mathbf u=-\beta_k\big(\mathbf u-\boldsymbol\mu(\mathbf x,\mathbf u,m)\big)\,dt+\sigma_k\,d\mathbf W,\qquad d\mathbf x=\mathbf u\,dt,
\end{equation}
with $\beta_k=1/\tau^{u}_k$, velocity time scales $\tau^u_k$ of 30, 5, 15 and 10 min, and $\sigma_k=s_k c_v\sqrt{2\beta_k}$ for state speeds $s_k$ of 1.8, 1.0, 0.6 and 1.0 m s$^{-1}$ and $c_v=0.3$. The preferred velocity has speed $s_k$ and blends the current heading $\hat{\mathbf u}=\mathbf u/|\mathbf u|$ with a drive $\mathbf g=w_h\mathbf g_h+\mathbf g_p+\mathbf g_c$,
\begin{equation}
\label{eq:drive}
\boldsymbol\mu=s_k\,\frac{\mathbf b}{|\mathbf b|},\qquad \mathbf b=\big(1-\min(|\mathbf g|,1)\big)\,\hat{\mathbf u}+\min(|\mathbf g|,1)\,\frac{\mathbf g}{|\mathbf g|},
\end{equation}
so the current heading dominates for small $|\mathbf g|$ and the drive determines the heading for $|\mathbf g|\geq1$. The habitat and pod contributions are
\begin{align*}
\mathbf g_h &= \frac{\nabla\log p_m}{|\nabla\log p_m|}\min(\ell|\nabla\log p_m|,1),\\
\mathbf g_p &= \frac{\bar{\mathbf x}_{\mathrm{pod}}-\mathbf x}{\max(d,1\,\mathrm m)}
\,\mathrm{clip}\big((d-d_p)/d_p,0,1\big),
\end{align*}
where $\ell=2$ km, $w_h=0.4$, $d=|\bar{\mathbf x}_{\mathrm{pod}}-\mathbf x|$ and $d_p=1.5$ km. The coast drive is $\mathbf g_c=2\,\mathrm{clip}(1-D/D_c,0,1)\,\hat{\mathbf e}_c$, with $D$ the distance to water shallower than 10 m, $D_c=300$ m and $\hat{\mathbf e}_c$ the unit vector away from it. The analytical OU transition applies over a step with fixed preferred velocity and behavioral parameters. The complete process depends on the evolving position and heading. Steps into water shallower than 10 m reflect the shoreward velocity component. Equation~(\ref{eq:drive}) assumes nonzero vectors wherever directions are normalized. The weighted drive term vanishes by continuity for zero drive, as does the habitat term for zero density gradient.

For comparison with MUTE-DSS, we use the zero-mean OU velocity model of the earlier twin, $\boldsymbol\mu=\mathbf 0$, stepped by Euler--Maruyama, $\mathbf u_{i+1}=(1-\alpha\,\Delta t)\,\mathbf u_i+\sigma\sqrt{\Delta t}\,\boldsymbol\epsilon_i$. Because the published fit is not available, its parameters are set from the travel state: $\alpha=1/1800$ s$^{-1}$, and $\sigma$ such that the continuous-time stationary mean speed, $\sigma_u\sqrt{\pi/2}$ for the Rayleigh-distributed speed with per-axis standard deviation $\sigma_u=\sigma/\sqrt{2\alpha}$, equals 1.8 m s$^{-1}$. This gives $\sigma_u=1.44$ m s$^{-1}$ and $\sigma=0.048$ m s$^{-3/2}$. The coefficient of variation $c_v$ of the habitat model does not enter. Both models are shown in Fig.~\ref{fig:animals}d.

The planner uses a 60 min forecast from one particle of the tracking filter of Sec.~\ref{sec:sensors}, as in MUTE-DSS. The particle's position and velocity are propagated with 5 min steps in the travel state, and the animal is held at the forecast end beyond the horizon. One realization strays from the ensemble mean by 0.8, 2.1 and 4.5 km RMS after 15, 30 and 60 min, and by 12.6 km after 4 h (Fig.~\ref{fig:animals}f). This increase in position uncertainty limits how far ahead we can predict the location of a whale. For a two-dimensional OU velocity with per-axis standard deviation $\sigma_u$ and rate $\alpha$, a realization started from a known velocity departs from the ensemble mean by $(2\sigma_u/\alpha)\big[\alpha t-\tfrac32+2e^{-\alpha t}-\tfrac12e^{-2\alpha t}\big]^{1/2}$ RMS, which gives 0.9, 2.1, 4.5 and 13.2 km.

\subsection{Sensors and data assimilation}
\label{sec:sensors}
Each pod is tracked by a sequential Monte Carlo filter with 500 particles that propagate the movement model above. A visual sighting at  $\mathbf y$ with Gaussian position error $\sigma_s=400$ m multiplies the particle weights by $\exp(-|\mathbf x-\mathbf y|^2/2\sigma_s^2)$. The probability of hydrophone detection of a call originating from a particle  at $\mathbf x$ is $P_d(\mathbf x)=\Phi\big([\mathrm{SL}_c-\mathrm{TL}(\mathbf x)-\mathrm{NL}-\mathrm{DT}]/\sigma_d\big)$, where $\Phi$ denotes the standard normal cumulative distribution function with call source level $\mathrm{SL}_c=155$ dB re 1 $\mu$Pa m~\cite{holt2009speaking}, noise level NL in the call band, detection threshold DT $=10$ dB and $\sigma_d=3$ dB. We use the twin's ambient estimate of NL for detections and the simulated total level at the station, ambient plus ships, for non-detections. For a detection, $n$ calls multiply the weights by $1-(1-P_d)^n$, and a listening interval without detection by $(1-P_d)^{n}$ for the expected call count $n$. Systematic resampling follows when the effective sample size falls below half the particle count, with Gaussian roughening of the positions. In the simulations, one sighting of a randomly chosen animal arrives at random with a mean interval of 30 min across the twin, and the eleven hydrophones listen continuously.

Each vessel's source-level bias $b_s$ (dB) is estimated from hydrophone band levels by sequential scalar extended Kalman updates. With prior standard deviation 6 dB and random-walk drift 1 dB h$^{-1/2}$, the predicted level in band $k$ is $\hat y_k=10\log_{10}\big[\sum_s10^{(\mathrm{RL}_{sk}+b_s)/10}+10^{A_k/10}\big]$, with $\mathrm{RL}_{sk}$ the modeled level of vessel $s$ and $A_k$ the ambient level, so the observation Jacobian $h_s=\partial\hat y_k/\partial b_s$ is vessel $s$'s intensity share. Each band updates $b_s\leftarrow b_s+K_s(y_k-\hat y_k)$ with $K_s=P_sh_s/(\sum_{s'}h_{s'}^2P_{s'}+R)$ and $P_s\leftarrow\max\big(P_s(1-K_sh_s),P_{\min}\big)$. Here $R=(3^2+4^2)\,n_b$ dB$^2$ inflates the measurement variance by the TL error and by the number of bands $n_b$, because the bands share one propagation error. We set $P_{\min}=1$ dB$^2$. Each vessel--hydrophone pair is updated at most every 5 min, although every audible vessel enters the predicted level. Only bands up to 2 kHz are used, and only vessels with more than 5 percent of the received intensity in some band. The estimate shifts the twin's hydrophone predictions only; the speed planner uses the source model without it.

\section*{Acknowledgments}
This study was supported by Mitacs, Transport Canada, and Clear Seas through the Quiet-Vessel Initiative (QVI). We thank Dr.~Paul Blomerus and Ms.~Tessa Coulthard for feedback, and Dr.~David Rosen and Dr.~Andrew W.~Trites for advice on marine biology and conservation.

\section*{Author Declarations}
\subsection*{Conflict of interest}
The authors have no conflicts to disclose.

\section*{Data Availability}
The data that support the findings of this study are available from the corresponding author upon reasonable request. Public environmental inputs include GEBCO 2020 bathymetry~\cite{gebco2020grid} and NOAA electronic navigational charts (\url{https://nauticalcharts.noaa.gov/charts/noaa-enc.html}), from which the 145 traffic-separation features were taken; the five connectors where the United States charts end were digitized by hand from the Canadian charted routes and are part of the twin's region files. Killer-whale occurrences are the \emph{Orcinus orca} records of OBIS~\cite{obis2025} in the box 47.0--50.5$^\circ$N, 125.8--122.0$^\circ$W, accessed on 17 December 2026 (4810 records).

The sediment provinces are approximate polygons drawn from general geological descriptions of the Salish Sea (Fraser-derived muds in the Strait of Georgia, deltaic silts and sands off the Fraser delta, tidally scoured gravel and cobble in Haro Strait and Boundary Pass, glacial sands and gravels in the Strait of Juan de Fuca) and assigned the sediment classes of~\cite[Table 1.3]{jensen2011computational}; the C1M1 analyses use sand at the animal. The ECHO slowdown polygon is likewise hand-digitized and approximate (Table~\ref{tab:params}).

Sound-speed profiles use monthly physics fields from the SalishSeaCast NEMO model v21-11, provided by UBC EOAS~\cite{soontiens2016storm,soontiens2017modelling}. The dataset is \href{https://salishsea.eos.ubc.ca/erddap/info/ubcSSg3DPhysicsFields1moV21-11/index.html}{\texttt{ubcSSg3D}\allowbreak\texttt{PhysicsFields1mo}\allowbreak\texttt{V21-11}} on the SalishSeaCast ERDDAP server. The bundled monthly climatology covers 2017--2023 at ten stations; the August profiles use its August means.

\section*{Code Availability}
The DART solver, the digital-twin software, and the scripts that produce every result and figure of this paper are available from the corresponding author on reasonable request.

\bibliographystyle{IEEEtran}
\bibliography{diff_beam_refs,companion_refs}

\begin{thebibliography}{10}
\providecommand{\url}[1]{#1}
\csname url@samestyle\endcsname
\providecommand{\newblock}{\relax}
\providecommand{\bibinfo}[2]{#2}
\providecommand{\BIBentrySTDinterwordspacing}{\spaceskip=0pt\relax}
\providecommand{\BIBentryALTinterwordstretchfactor}{4}
\providecommand{\BIBentryALTinterwordspacing}{\spaceskip=\fontdimen2\font plus
\BIBentryALTinterwordstretchfactor\fontdimen3\font minus
  \fontdimen4\font\relax}
\providecommand{\BIBforeignlanguage}[2]{{%
\expandafter\ifx\csname l@#1\endcsname\relax
\typeout{** WARNING: IEEEtran.bst: No hyphenation pattern has been}%
\typeout{** loaded for the language `#1'. Using the pattern for}%
\typeout{** the default language instead.}%
\else
\language=\csname l@#1\endcsname
\fi
#2}}
\providecommand{\BIBdecl}{\relax}
\BIBdecl

\bibitem{duarte2021soundscape}
C.~M. Duarte, L.~Chapuis, S.~P. Collin, D.~P. Costa, R.~P. Devassy, V.~M.
  Eguiluz, C.~Erbe, T.~A.~C. Gordon, B.~S. Halpern, H.~R. Harding, M.~N.
  Havlik, M.~Meekan, N.~D. Merchant, J.~L. Miksis-Olds, M.~Parsons,
  M.~Predragovic, A.~N. Radford, C.~A. Radford, S.~D. Simpson, H.~Slabbekoorn,
  E.~Staaterman, I.~C. Van~Opzeeland, J.~Winderen, X.~Zhang, and F.~Juanes,
  ``The soundscape of the {Anthropocene} ocean,'' \emph{Science}, vol. 371, no.
  6529, p. eaba4658, 2021.

\bibitem{erbe2019effects}
C.~Erbe, S.~A. Marley, R.~P. Schoeman, J.~N. Smith, L.~E. Trigg, and C.~B.
  Embling, ``The effects of ship noise on marine mammals---a review,''
  \emph{Frontiers in Marine Science}, vol.~6, p. 606, 2019.

\bibitem{richardson1995marine}
W.~J. Richardson, C.~R. Greene, Jr., C.~I. Malme, and D.~H. Thomson,
  \emph{Marine Mammals and Noise}.\hskip 1em plus 0.5em minus 0.4em\relax
  Academic Press, 1995.

\bibitem{veirs2016ship}
S.~Veirs, V.~Veirs, and J.~D. Wood, ``Ship noise extends to frequencies used
  for echolocation by endangered killer whales,'' \emph{PeerJ}, vol.~4, p.
  e1657, 2016.

\bibitem{holt2009speaking}
M.~M. Holt, D.~P. Noren, V.~Veirs, C.~K. Emmons, and S.~Veirs, ``Speaking up:
  Killer whales ({{\emph{Orcinus orca}}}) increase their call amplitude in
  response to vessel noise,'' \emph{The Journal of the Acoustical Society of
  America}, vol. 125, no.~1, pp. EL27--EL32, 2009.

\bibitem{macgillivray2019slowing}
A.~O. MacGillivray, Z.~Li, D.~E. Hannay, K.~B. Trounce, and O.~M. Robinson,
  ``Slowing deep-sea commercial vessels reduces underwater radiated noise,''
  \emph{The Journal of the Acoustical Society of America}, vol. 146, no.~1, pp.
  340--351, 2019.

\bibitem{joy2019potential}
R.~Joy, D.~Tollit, J.~Wood, A.~MacGillivray, Z.~Li, K.~Trounce, and
  O.~Robinson, ``Potential benefits of vessel slowdowns on endangered southern
  resident killer whales,'' \emph{Frontiers in Marine Science}, vol.~6, p. 344,
  2019.

\bibitem{leaper2019role}
R.~Leaper, ``The role of slower vessel speeds in reducing greenhouse gas
  emissions, underwater noise and collision risk to whales,'' \emph{Frontiers
  in Marine Science}, vol.~6, p. 505, 2019.

\bibitem{imo2023revised}
{International Maritime Organization (IMO)}, ``Revised guidelines for the
  reduction of underwater radiated noise from shipping to address adverse
  impacts on marine life,'' Marine Environment Protection Committee (MEPC),
  Tech. Rep., 2023.

\bibitem{imo2024urn}
\BIBentryALTinterwordspacing
{International Maritime Organization}, ``Revised guidelines for the reduction
  of underwater radiated noise from shipping to address adverse impacts on
  marine life,'' International Maritime Organization, London, United Kingdom,
  Circular MEPC.1/Circ.906/Rev.1, Nov. 2024, issued 15 November 2024. [Online].
  Available:
  \url{https://wwwcdn.imo.org/localresources/en/MediaCentre/Documents/MEPC.1-Circ.906-Rev.1\%20-\%20Revised\%20Guidelines\%20For\%20The\%20Reduction\%20Of\%20Underwater\%20Radiated.pdf}
\BIBentrySTDinterwordspacing

\bibitem{lee2022real}
J.-H. Lee, Y.-S. Nam, Y.~Kim, Y.~Liu, J.~Lee, and H.~Yang, ``Real-time digital
  twin for ship operation in waves,'' \emph{Ocean Engineering}, vol. 266, p.
  112867, 2022.

\bibitem{tzachor2023digital}
A.~Tzachor, O.~Hendel, and C.~E. Richards, ``Digital twins: a stepping stone to
  achieve ocean sustainability?'' \emph{npj Ocean Sustainability}, vol.~2,
  p.~16, 2023.

\bibitem{venkateshwaran2024multi}
A.~Venkateshwaran, I.~K. Deo, J.~Jelovica, and R.~K. Jaiman, ``A
  multi-objective optimization framework for reducing the impact of ship noise
  on marine mammals,'' \emph{Ocean Engineering}, vol. 310, p. 118687, 2024.

\bibitem{venkateshwaran2025mute}
A.~Venkateshwaran, I.~K. Deo, and R.~K. Jaiman, ``{MUTE-DSS}: A
  digital-twin-based decision support system for minimizing underwater radiated
  noise in ship voyage planning,'' \emph{Ocean Engineering}, vol. 343, p.
  123343, 2026.

\bibitem{deo2025data}
I.~K. Deo, A.~Venkateshwaran, and R.~K. Jaiman, ``A physics-guided
  probabilistic surrogate modeling framework for digital twins of underwater
  radiated noise,'' \emph{Ocean Engineering}, vol. 358, p. 125461, 2026.

\bibitem{hursky2004adjoint}
P.~Hursky, M.~B. Porter, B.~D. Cornuelle, W.~S. Hodgkiss, and W.~A. Kuperman,
  ``Adjoint modeling for acoustic inversion,'' \emph{The Journal of the
  Acoustical Society of America}, vol. 115, no.~2, pp. 607--619, 2004.

\bibitem{chitre2023differentiable}
M.~Chitre, ``Differentiable ocean acoustic propagation modeling,'' in
  \emph{{OCEANS} 2023 -- Limerick}.\hskip 1em plus 0.5em minus 0.4em\relax
  IEEE, 2023, pp. 1--8.

\bibitem{lytaev2024automatically}
M.~Lytaev, ``Automatically differentiable higher-order parabolic equation for
  real-time underwater sound speed profile sensing,'' \emph{Journal of Marine
  Science and Engineering}, vol.~12, no.~11, p. 1925, 2024.

\bibitem{stanziola2023jwave}
A.~Stanziola, S.~R. Arridge, B.~T. Cox, and B.~E. Treeby, ``j-{W}ave: An
  open-source differentiable wave simulator,'' \emph{SoftwareX}, vol.~22, p.
  101338, 2023.

\bibitem{teh2022adjoint}
A.~Teh, M.~O'Toole, and I.~Gkioulekas, ``Adjoint nonlinear ray tracing,''
  \emph{ACM Transactions on Graphics}, vol.~41, no.~4, pp. 126:1--126:13, 2022.

\bibitem{pisha2023bellhopcuda}
L.~A. Pisha, J.~Snider, K.~Jackson, and J.~S. Jaffe, ``Introducing
  bellhopcxx/bellhopcuda: Modern, parallel {BELLHOP(3D)},'' \emph{The Journal
  of the Acoustical Society of America}, vol. 153, no. 3\_Supplement, p. A218,
  2023.

\bibitem{diffjax_methods2026}
\BIBentryALTinterwordspacing
I.~K. Deo, T.~K. Deo, A.~Venkateshwaran, and R.~K. Jaiman, ``{DART}:
  Differentiable acoustic ray tracing with {Gaussian} beams for underwater
  sound propagation and inversion,'' arXiv:2611.35483 [cs.SD], 2026. [Online].
  Available: \url{https://arxiv.org/abs/2611.35483}
\BIBentrySTDinterwordspacing

\bibitem{porter1987gaussian}
M.~B. Porter and H.~P. Bucker, ``Gaussian beam tracing for computing ocean
  acoustic fields,'' \emph{The Journal of the Acoustical Society of America},
  vol.~82, no.~4, pp. 1349--1359, 1987.

\bibitem{porter2019beam}
M.~B. Porter, ``Beam tracing for two- and three-dimensional problems in ocean
  acoustics,'' \emph{The Journal of the Acoustical Society of America}, vol.
  146, no.~3, pp. 2016--2029, 2019.

\bibitem{jensen2011computational}
F.~B. Jensen, W.~A. Kuperman, M.~B. Porter, and H.~Schmidt, \emph{Computational
  Ocean Acoustics}, 2nd~ed.\hskip 1em plus 0.5em minus 0.4em\relax Springer,
  2011.

\bibitem{gebco2020grid}
{GEBCO Compilation Group}, ``{GEBCO} 2020 grid,'' General Bathymetric Chart of
  the Oceans, 2020.

\bibitem{soontiens2016storm}
N.~Soontiens, S.~E. Allen, D.~Latornell, K.~Le~Sou{\"e}f, I.~Machuca, J.-P.
  Paquin, Y.~Lu, K.~Thompson, and V.~Korabel, ``Storm surges in the {Strait of
  Georgia} simulated with a regional model,'' \emph{Atmosphere-Ocean}, vol.~54,
  no.~1, pp. 1--21, 2016.

\bibitem{soontiens2017modelling}
N.~Soontiens and S.~E. Allen, ``Modelling sensitivities to mixing and advection
  in a sill-basin estuarine system,'' \emph{Ocean Modelling}, vol. 112, pp.
  17--32, 2017.

\bibitem{obis2025}
\BIBentryALTinterwordspacing
{OBIS}, ``Ocean biodiversity information system,'' Intergovernmental
  Oceanographic Commission of UNESCO, 2026, \emph{Orcinus orca} occurrence
  records, accessed 2026. [Online]. Available: \url{https://obis.org}
\BIBentrySTDinterwordspacing

\bibitem{macgillivray2021reference}
A.~O. MacGillivray and C.~A.~F. de~Jong, ``A reference spectrum model for
  estimating source levels of marine shipping based on automated identification
  system data,'' \emph{Journal of Marine Science and Engineering}, vol.~9,
  no.~4, p. 369, 2021.

\bibitem{dijkstra1959note}
E.~W. Dijkstra, ``A note on two problems in connexion with graphs,''
  \emph{Numerische Mathematik}, vol.~1, pp. 269--271, 1959.

\bibitem{imo1972colregs}
{International Maritime Organization}, ``Convention on the international
  regulations for preventing collisions at sea ({COLREGs}),'' IMO, London,
  1972.

\bibitem{southall2019marine}
B.~L. Southall, J.~J. Finneran, C.~Reichmuth, P.~E. Nachtigall, D.~R. Ketten,
  A.~E. Bowles, W.~T. Ellison, D.~P. Nowacek, and P.~L. Tyack, ``Marine mammal
  noise exposure criteria: updated scientific recommendations for residual
  hearing effects,'' \emph{Aquatic Mammals}, vol.~45, no.~2, pp. 125--232,
  2019.

\bibitem{ittc2024cfd}
\BIBentryALTinterwordspacing
{International Towing Tank Conference}, ``Practical guidelines for ship {CFD}
  applications,'' International Towing Tank Conference, Tech. Rep.
  7.5-03-02-03, Revision 02, 2024. [Online]. Available:
  \url{https://www.ittc.info/media/11958/75-03-02-03.pdf}
\BIBentrySTDinterwordspacing

\bibitem{kingma2014adam}
\BIBentryALTinterwordspacing
D.~P. Kingma and J.~Ba, ``Adam: A method for stochastic optimization,'' in
  \emph{Proceedings of the 3rd International Conference on Learning
  Representations (ICLR)}, 2015. [Online]. Available:
  \url{https://arxiv.org/abs/1412.6980}
\BIBentrySTDinterwordspacing

\bibitem{das1997closer}
I.~Das and J.~E. Dennis, ``A closer look at drawbacks of minimizing weighted
  sums of objectives for {Pareto} set generation in multicriteria optimization
  problems,'' \emph{Structural Optimization}, vol.~14, no.~1, pp. 63--69, 1997.

\bibitem{haimes1971bicriterion}
Y.~Y. Haimes, L.~S. Lasdon, and D.~A. Wismer, ``On a bicriterion formulation of
  the problems of integrated system identification and system optimization,''
  \emph{IEEE Transactions on Systems, Man, and Cybernetics}, vol. SMC-1, no.~3,
  pp. 296--297, 1971.

\bibitem{miettinen1998nonlinear}
K.~Miettinen, \emph{Nonlinear Multiobjective Optimization}.\hskip 1em plus
  0.5em minus 0.4em\relax Boston, MA: Springer, 1998.

\bibitem{nocedal2006numerical}
J.~Nocedal and S.~J. Wright, \emph{Numerical Optimization}, 2nd~ed.\hskip 1em
  plus 0.5em minus 0.4em\relax New York: Springer, 2006.

\bibitem{weatherall2015new}
P.~Weatherall, K.~M. Marks, M.~Jakobsson, T.~Schmitt, S.~Tani, J.~E. Arndt,
  M.~Rovere, D.~Chayes, V.~Ferrini, and R.~Wigley, ``A new digital bathymetric
  model of the world's oceans,'' \emph{Earth and Space Science}, vol.~2, no.~8,
  pp. 331--345, 2015.

\bibitem{francois1982sound}
R.~E. Francois and G.~R. Garrison, ``Sound absorption based on ocean
  measurements. {Part II}: Boric acid contribution and equation for total
  absorption,'' \emph{The Journal of the Acoustical Society of America},
  vol.~72, no.~6, pp. 1879--1890, 1982.

\bibitem{vfpa2023echo}
\BIBentryALTinterwordspacing
{Vancouver Fraser Port Authority}, ``{ECHO} program: 2022 annual report,''
  Vancouver Fraser Port Authority, Vancouver, Canada, Tech. Rep., March 2023.
  [Online]. Available:
  \url{https://www.portvancouver.com/sites/default/files/2025-01/2022-ECHO-Annual-Report-ENG.pdf}
\BIBentrySTDinterwordspacing

\bibitem{leblanc1980underwater}
L.~R. LeBlanc and F.~H. Middleton, ``An underwater acoustic sound velocity data
  model,'' \emph{The Journal of the Acoustical Society of America}, vol.~67,
  no.~6, pp. 2055--2062, 1980.

\bibitem{aiello2015spthin}
M.~E. Aiello-Lammens, R.~A. Boria, A.~Radosavljevic, B.~Vilela, and R.~P.
  Anderson, ``{spThin}: an {R} package for spatial thinning of species
  occurrence records for use in ecological niche models,'' \emph{Ecography},
  vol.~38, no.~5, pp. 541--545, 2015.

\bibitem{baird2005factors}
R.~W. Baird, M.~B. Hanson, and L.~M. Dill, ``Factors influencing the diving
  behaviour of fish-eating killer whales: sex differences and diel and
  interannual variation in diving rates,'' \emph{Canadian Journal of Zoology},
  vol.~83, no.~2, pp. 257--267, 2005.

\bibitem{wright2017finescale}
B.~M. Wright, J.~K.~B. Ford, G.~M. Ellis, V.~B. Deecke, A.~D. Shapiro, B.~C.
  Battaile, and A.~W. Trites, ``Fine-scale foraging movements by fish-eating
  killer whales ({{\emph{Orcinus orca}}}) relate to the vertical distributions
  and escape responses of salmonid prey ({{\emph{Oncorhynchus}}} spp.),''
  \emph{Movement Ecology}, vol.~5, p.~3, 2017.

\bibitem{johnson2008continuous}
D.~S. Johnson, J.~M. London, M.-A. Lea, and J.~W. Durban, ``Continuous-time
  correlated random walk model for animal telemetry data,'' \emph{Ecology},
  vol.~89, no.~5, pp. 1208--1215, 2008.

\end{thebibliography}
\end{document}